\documentclass[twocolumn]{aastex7}
\usepackage{amsmath,mathtools,bm}
\usepackage{etoolbox}
\AfterEndEnvironment{equation}{\ignorespaces}
\AfterEndEnvironment{equation*}{\ignorespaces}
\AfterEndEnvironment{align}{\ignorespaces}
\AfterEndEnvironment{align*}{\ignorespaces}
\usepackage{booktabs,array}
\usepackage[utf8]{inputenc}
\usepackage{verbatim}
\usepackage{caption,placeins,needspace}
\usepackage[nameinlink,noabbrev]{cleveref}

\setcitestyle{numbers,square,comma}
\makeatletter\renewcommand\NAT@sort{2}\renewcommand\NAT@cmprs{1}\makeatother

\newcommand{\E}{\mathbb{E}}

\newcommand{\dd}{\,\mathrm{d}}
\newcommand{\ind}{\mathbf{1}}

\shorttitle{A distributional geometry for governing the commons}
\shortauthors{Norberg \& Anderies}

\begin{document}

\title{Who exits, who extracts, who gains: A distributional geometry for governing the commons}

\author[orcid=0000-0003-1861-5030]{Jon Norberg}
\affiliation{Department of Ecology, Environment and Plant Sciences, Stockholm University, Stockholm, Sweden}
\email{jon.norberg@su.se}
\correspondingauthor{Jon Norberg}

\author[orcid=0000-0002-0138-8655]{John M. Anderies}
\affiliation{School of Human Evolution and Social Change and School of Sustainability, Arizona State University, Tempe, AZ 85281, USA}
\email{m.anderies@asu.edu}


\begin{abstract}
Resource abundance depends not only on extraction capacity but on who continues harvesting as stocks decline. We develop a general social--ecological framework that formally integrates actor heterogeneity, resource dynamics, and income inequality. Each actor has an exit threshold, below which harvesting is no longer worthwhile, and an impact potential, the actor's maximum extraction pressure relative to ecological renewal. Ordering actors by threshold produces two curves: participation driven by harvesting incentives and participation required to balance renewal. Their shapes encode the distributions of thresholds and impacts and how they are paired; their intersection determines the resource attractor. Changing these pairings can shift the attractor without changing either marginal distribution. Policies yielding identical resource levels can nevertheless produce different income inequalities. This geometry makes governance outcomes comparable across contexts.

\medskip
\noindent\textbf{One-sentence summary.}
Commons outcomes depend on who remains active as resources decline, the pressure
they exert, and how policy reallocates benefits.
\end{abstract}

\addtocontents{toc}{\protect\setcounter{tocdepth}{-1}}
\section{Introduction}

While shared resources decline through aggregate harvesting pressure, neither extraction nor the impacts of resource depletion are distributed evenly across users. As a fishery, forest, pasture, or groundwater system deteriorates, some users leave because alternatives become more attractive; others remain because they lack alternatives, hold access rights, or have technology that keeps extraction profitable. These differences shape both ecological outcomes and the distribution of costs and benefits. A central problem for governance is therefore to understand who exits, who continues to extract, who gains, and who loses.

These differences are structured by income, health, education, gendered constraints, social networks, credit, technology, and alternative livelihoods. They shape who participates in resource use, who can comply with rules, and who benefits from interventions \citep{ref1,ref2,ref3,ref4,ref5,ref6,ref7}. Socio-economic heterogeneity is thus a central mechanism through which sustainability and equity become jointly determined.

Field research has made this point empirically. In small-scale fisheries, household differences translate into different behavioral responses to ecological change \citep{ref3,ref4}. In one survey, 141 Kenyan fishers were asked whether they would continue, adapt, or stop fishing under sustained declines in their normal catch \citep{ref3}. At a 50\% decline, predicted exit probability rose with household wealth and occupational multiplicity (Fig. 1, left). Separate questions about occupational changes during the previous five years showed that entry and exit reflected different combinations of income, lost opportunities, legislation, age, and health (Fig. 1, right). Participation is therefore not a representative decision but a socially structured distribution of actor-specific exit points.

\begin{figure*}[tbp]
\centering
\includegraphics[width=\textwidth]{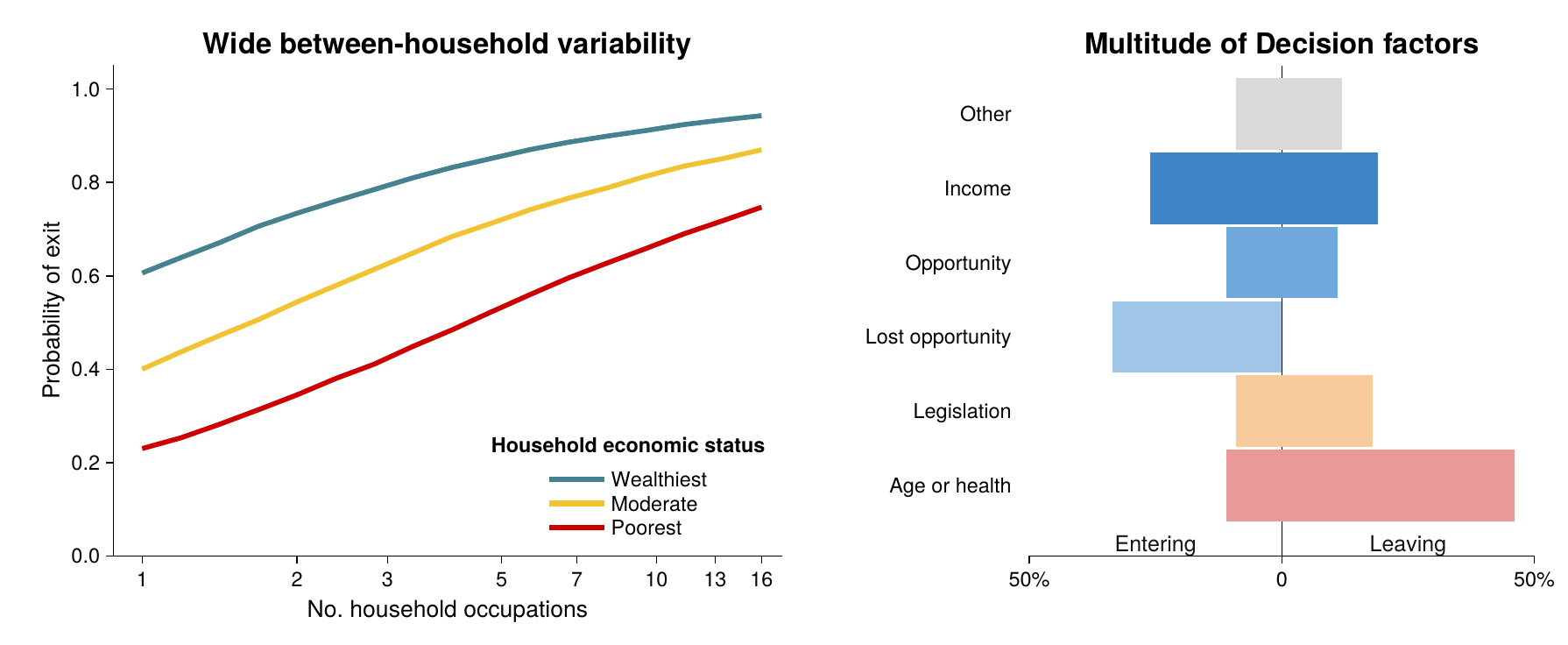}
\caption{Left, estimated fitted probability of stopping fishing given a scenario with sustained 50\% decline in normal catch among 141 Kenyan fishers, by relative household wealth and occupational multiplicity (occupations held across all household members); poorer households with fewer occupations were least likely to exit. Right, self-reported reasons for entering fishing during the previous five years (current fishers, n=45; leftward bars) or leaving it during that period (households with former fishers, n=18; rightward bars). Together, the panels show that participation responds to both declining catch and actor-specific opportunities and constraints, motivating a distribution of exit thresholds rather than a representative user. Adapted from \citealp{ref3}.}
\label{fig:main1}
\end{figure*}

Yet much of the formal policy evaluation literature still relies on bioeconomic models in which effort is aggregated and actors are treated as homogeneous or nearly so \citep{ref8,ref9,ref10,ref11,ref12}. This simplification is analytically convenient, but it comes with a cost. It obscures distributional outcomes, masks feasibility constraints, and can make policies appear efficient on paper even when they fail in practice. These challenges are amplified because socio-economic contexts vary markedly between localities while inequalities within communities can be substantial and persistent. Governance aimed at sustainable development must therefore confront two linked realities: local contexts differ and, within any context, resource users differ in ways that matter for both sustainability and justice.

A growing empirical and narrative literature has analyzed how inequality and socio-economic heterogeneity shape governance outcomes, compliance, and legitimacy \citep{ref5,ref6,ref13,ref14,ref15,ref16,ref17}. These insights are not yet consistently integrated into tractable quantitative models used for policy comparison and institutional design. Even when models acknowledge heterogeneity, they often lack a common scaling that allows different resource systems to be compared when stock sizes, prices, technologies, and livelihood landscapes differ.

The problem has clear antecedents in economics. Aggregation theory explains why heterogeneous actors cannot generally be replaced by an average actor \citep{ref18,ref19,ref20}; labor and Roy-type selection models explain participation across activities \citep{ref21,ref22}; threshold and cobweb models show how ordered curves shape aggregate dynamics \citep{ref23,ref24}; and work in environmental economics developed the theory of price, quantity, and property-rights instruments \citep{ref25,ref26,ref27}. These foundations motivate a complementary question: how can socially structured differences in participation and impact be represented jointly, so that their ecological and distributional consequences can be understood within the same analytical framework?

We derive a distributional geometry that connects heterogeneous resource users to ecological attractors and policy outcomes. Non-dimensionalization places actors' exit thresholds on the resource-density axis and expresses their impact potentials relative to ecological renewal. The resulting construction reveals why averages, and even the separate distributions of thresholds and impacts, can be insufficient: ecological outcomes depend on which impacts are carried by actors who remain active as the resource declines. By incorporating the joint distribution of thresholds and impacts, our actor-level representation connects ecological outcomes to participation, resource rent, and the distributional consequences of policy.

Our objective is to establish these structural relationships in a mathematical framework rather than estimate their magnitude in a particular community. We therefore develop a theoretical analysis supported by formal derivations and controlled comparisons in which selected features of the actor population are varied while others are held fixed. This design distinguishes effects of thresholds, impact potentials, and their pairing that would generally be entangled in observational data. Case-specific calibration addresses a different question: where does a particular system lie within this geometry and how well do the stated behavioral and ecological assumptions describe it? The present contribution is the analytical structure needed to precisely formulate that question and interpret its answer.

\section{A distributional bioeconomic framework}

We start from a standard bioeconomic resource-use problem and first write it in dimensional form, i.e. variables still carry their ordinary empirical units: stock is measured in biomass or abundance, time in years or seasons, effort in actor-specific effort units, and returns in monetary or revenue-equivalent units. This formulation is useful because it shows how the model connects to field quantities before any scaling is introduced.

Let \(x\) denote the stock of a renewable resource, \(r\) its intrinsic regeneration rate, \(K\) its carrying capacity, and \(e_i\) the harvesting effort of actor \(i\). Harvest by actor \(i\) is proportional to stock, effort, and catchability \(q_i\). A minimal model for stock and effort dynamics is
\begin{equation}
\frac{dx}{dt}=rx\left(1-\frac{x}{K}\right)-x\sum_{i=1}^{N}q_i e_i.
\label{eq:main1}
\end{equation}
Individual effort \(e_i\) is a dynamic variable that reflects each user's behavioral decision. Each actor has a finite effort endowment \(\bar e_i\) constrained by sleep, health, and obligations, which can be allocated either to harvesting or to alternative activities. We summarize the value of those alternatives by \(w_i\), interpreted broadly as the revenue-equivalent return to non-resource activities. This may include wages, farming, tourism, migration, risk, norms, obligations, debt, switching costs, or other constraints expressed as effective outside options. The actor's revenue-valued payoff is
\begin{equation}
V_i(e_i, x)=p q_i x e_i+w_i(\bar e_i-e_i),
\label{eq:main2}
\end{equation}
where \(p\) is the resource price.

The value function need not be interpreted narrowly as cash income. Social obligations, occupational identity, autonomy, and other nonmonetary considerations can affect the value of harvesting relative to alternative activities. Some effects enter through feasible outside returns, harvesting efficiency, or effort constraints; others require additional terms in the value function. The linear specification used here isolates the threshold-impact mechanism. For example, an activity-dependent cost of losing occupational identity can favor continued harvesting even when its monetary return falls below that of an alternative activity. Supplementary Materials, section S2, gives an explicit illustration and distinguishes behavioral valuation from the monetary incomes reported below.

The marginal gain from changing effort is
\begin{equation}
\frac{\partial V_i}{\partial e_i}=p q_i x-w_i.
\label{eq:main3}
\end{equation}
Harvesting becomes attractive when \(p q_i x>w_i\), and unattractive when \(p q_i x<w_i\). We assume that effort adjusts in the direction of this incentive gap at rate \(a_i\), with an upper bound \(\bar e_i\):
\begin{equation}
\frac{de_i}{dt}=a_i(p q_i x-w_i), \qquad 0\leq e_i\leq \bar e_i.
\label{eq:main4}
\end{equation}
The dimensional formulation above is based on values one could estimate empirically for each case but it is not ideal for comparing between cases. A stock of 100 tonnes in one fishery and 10,000 tonnes in another may represent the same ecological condition if both are at half of carrying capacity. Likewise, a given effort level has different implications depending on the regeneration rate of the resource. We therefore nondimensionalize the model and rewrite the same stock-effort system in unit-free variables that can be compared across cases.

To generate  non-dimensional variables, we search for combinations of parameters that carry the units of the state variables. State variables can then be expressed as multiples of the non-dimensional variables (a number).  For example, the unit of \(K\)  is biomass. Thus the stock can be written \(x=yK\) and \(y\) is then the proportion (unitless) of carrying capacity, i.e. \(y=1\) means the resource biomass is at \(K\). Likewise, effort (e.g. harvest-year per year, i.e. \(e=0.5\) means a harvest effort of 6 months per year)  can be written as \(e_i=u_i r/q_i\) where \(q_i\) is ``impact per unit effort'' measured in biomass harvested per biomass stock per harvest-years, i.e. the units of \(q_i\) are 1/time as are the units of \(r\).  The ratio \(r/q\) is thus unitless and represents the relative rate of maximum resource renewal to resource extraction rate per unit effort. The non-dimensional variable \(u_i\) is thus effort measured in units of extraction rate per renewal rate.  Finally, we measure time in units of biological relevance, the intrinsic renewal time, \(1/r\), i.e. \(t=\tau (1/r)\).  Rearranging these definitions allows us to write the non-dimensional variables

\begin{equation}
y=\frac{x}{K}, \qquad \tau=rt, \qquad u_i=\frac{q_i e_i}{r}.
\label{eq:main5}
\end{equation}

Substituting the non-dimensional variables in Eq.~\eqref{eq:main5} into Eqs.~\eqref{eq:main1} and \eqref{eq:main4} and differentiating with respect to \(\tau\) (see derivation in Supplementary Materials) gives a simplified system Eqs.~\eqref{eq:main6} to \eqref{eq:main8}:

\begin{equation}
\frac{dy}{d\tau}=y\left(1-y-\sum_{i=1}^{N}u_i\right)
\label{eq:main6}
\end{equation}

\begin{equation}
\frac{du_i}{d\tau}=\alpha_i(y-\theta_i)
\label{eq:main7}
\end{equation}

\begin{equation}
0\leq u_i\leq \bar{u}_i
\label{eq:main8}
\end{equation}
where Eqs.~\eqref{eq:main7} and \eqref{eq:main8} are understood as projected dynamics on \([0,\bar{u}_i]\), so outward motion is set to zero at either boundary. The new non-dimensional parameters that emerge are
\begin{equation} 
\theta_i=\frac{w_i}{p q_i K} \qquad \bar{u}_i=\frac{q_i\bar e_i}{r} \qquad \alpha_i=\frac{a_i p K q_i^2}{r^2}.
\end{equation}

\begin{figure*}[tbp]
\centering
\includegraphics[width=\textwidth]{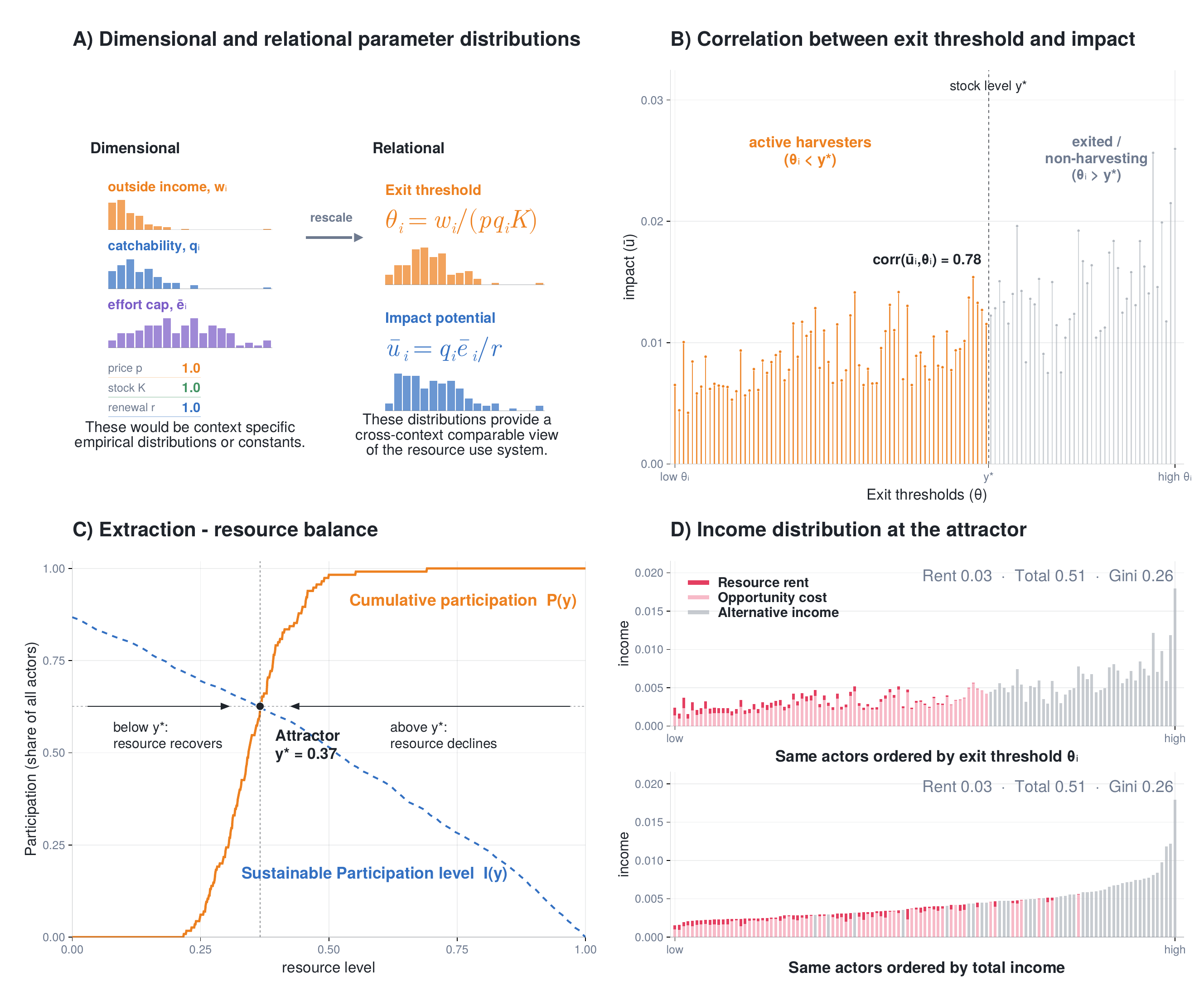}
\caption{The threshold--impact geometry links users, resource dynamics, and income. (A) Field variables are scaled into an exit threshold \(\theta_i\), the resource density below which actor \(i\) exits, and an impact potential \(\bar{u}_i\), the maximum harvesting pressure relative to ecological renewal. (B) Actors ordered by \(\theta_i\) show who remains active at each resource level and the pressure they can exert. (C) The attractor occurs where the participation curve \(P(y)\) intersects the sustainable-participation curve \(I(y)\). Under the equilibrium allocation of effort, for \(y<y^*\), participation is below the level required to balance renewal, so the resource recovers; for \(y>y^*\), participation exceeds that level, so the resource declines. During transients, resource change also depends on realized effort. (D) Dark red denotes resource rent, lighter shading denotes forgone outside earnings (opportunity cost), and grey denotes actual outside earnings, including those of partially active actors. Bar tops show total income. The upper income panel orders actors by exit threshold; the lower orders them by total income. The dimensional population is randomly sampled (115 actors, seed 42).}
\label{fig:main2}
\end{figure*}

The first parameter, \(\theta_i\), is the exit threshold (Fig. 2A), i.e. the density at which actor \(i\) is indifferent between harvesting and the outside option. This follows directly from the dimensional indifference condition \(p q_i x=w_i\). The threshold therefore lies on the same scale as resource density: actor \(i\) is willing to harvest when \(\theta_i<y\) and exits when \(\theta_i>y\). The second parameter, \(\bar{u}_i\), is the actor's impact potential. It is the maximum scaled pressure actor \(i\) can exert if fully active. It is shaped by gear, skill, access, technology, health, mobility, and available time. Because \(\bar{u}_i\) is measured relative to ecological regeneration, \(r\), the same actor effort has a larger impact in a slow-renewing system than in a fast-renewing one. Finally, the last parameter, \(\alpha_i\) measures how quickly actor \(i\) changes scaled harvesting pressure in response to the incentive gap \(y-\theta_i\), relative to ecological renewal.

The two actor-level quantities \(\theta_i\) and \(\bar{u}_i\) are linked through harvesting efficiency \(q_i\). Higher catchability lowers the exit threshold because harvesting remains profitable at lower stock levels, and raises impact potential because the same effort endowment produces greater pressure. This does not impose a fixed covariance between \(\theta_i\) and \(\bar{u}_i\), since outside options \(w_i\) and effort constraints \(\bar e_i\) also vary. It does mean that incentives and impacts are jointly produced by the underlying bioeconomic parameters.

The equilibrium geometry follows directly from the nondimensional bounded model. Because the difference between harvesting returns and the outside option only depends on y and not on the actor's current activity level, Eq.~\eqref{eq:main7} implies that an actor who prefers harvesting at the equilibrium resource level \(y\) (\(y^*>\theta_i\)) continues increasing activity toward their maximum, i.e. \(u_i \rightarrow \overline{u}_i\) whereas an actor who prefers the outside option (\(y^*<\theta_i\))  continues reducing activity toward zero, i.e. \(u_i \rightarrow 0\) . With distinct exit thresholds, at most one marginal actor satisfies \(\theta_i=y^*\). This actor is indifferent between harvesting and the outside option and may have \(0\le u_i^*\le\bar{u}_i\) in equilibrium (see Eq.~\eqref{eq:main7}). We include this case explicitly because a marginal actor can carry substantial impact even in a large population.

Given these considerations, Eq.~\eqref{eq:main6} implies that resource renewal and harvesting balance when
\begin{equation}
\underbrace{\sum_{i:\theta_i<y^*}\bar{u}_i}_{\text{Fully active users}} + \underbrace{u_m^*}_{\text{Marginal user}} = \underbrace{1-y^*}_{\text{Resource renewal}}
\label{eq:main9}
\end{equation}
where \(u^{*}_{m}\) is the scaled activity for the single marginal actor \(m\), for whom \(y^*=\theta_m\) (here assuming distinct exit thresholds for simplicity, with ties treated in Supplementary Materials, sections S3.1 and S4). Rearranging Eq.~\eqref{eq:main9} gives

\begin{equation}
u_m^*=1-\theta_m-\sum_{i:\theta_i<\theta_m}\bar{u}_i
\label{eq:main10}
\end{equation}
provided that \(0\le u_m^*\le\bar{u}_m\).

Non-dimensionalization allows this balance to be visualized using two curves on the same scale of effective participation. For clarity, first consider distinct exit thresholds and relabel actors so that \(\theta_1<\theta_2<\cdots<\theta_N\), carrying each actor's impact potential \(\bar{u}_i\) with that ordering (Fig. 2B). We express activity in full-user equivalents and divide by the population size. A fully active actor counts as one full-user equivalent, an inactive actor counts as zero, and an actor operating marginally counts as \(u_m/\bar{u}_m\).

At equilibrium, actors with exit thresholds below the resource level are fully active and each contributes one full-user equivalent; actors above it have exited; and actors exactly at the resource level contribute in proportion to their activity. Thus, participation measured as a proportion of the total harvesting population is given by
\begin{equation}
P(y^*)=\frac{1}{N}\left[\sum_{i=1}^{N}\mathbf{1}(\theta_i<y^*)+\sum_{m:\theta_m=y^*}\frac{u_m^*}{\bar{u}_m}\right].
\label{eq:main11}
\end{equation}
Plotting this proportion  against resource level gives the participation curve. Between two exit thresholds, no actor's incentive changes sign, so the same set of actors prefers harvesting and the curve is horizontal. At \(y=\theta_m\), actor \(m\) is indifferent and may operate anywhere between zero and maximum activity while the resource remains at that threshold. We represent these possible activity levels by a vertical segment from \((m-1)/N\) to \(m/N\) at \(y=\theta_m\). The impact curve that we define next will determine which point on this segment, if any, is consistent with resource balance.

The sustainable-participation curve asks how many full-user equivalents are needed to provide the pressure \(1-y\) that balances renewal. Starting with the lowest-threshold actor, we accumulate impact potentials until the required impact is reached. For a feasible resource level \(y<1\), let \(n\) be the first actor whose inclusion reaches this requirement, so that

\begin{equation}
\sum_{j=1}^{n-1}\bar{u}_j<1-y\le\sum_{j=1}^{n}\bar{u}_j
\label{eq:main12}
\end{equation}

The first \(n-1\) actors are counted as fully active, and the remaining pressure is expressed as a fraction of actor \(n\)'s impact potential needed to balance net resource growth. The impact curve is therefore
\begin{equation}
I(y)=\frac{1}{N}\left[\underbrace{n-1}_{\text{Full Users}}+\underbrace{\frac{1-y-\sum_{j=1}^{n-1}\bar{u}_j}{\bar{u}_n}}_{\text{Marginal User}}\right]
\label{eq:main13}
\end{equation}
with \(I(1)=0\). The first term counts full-user equivalents, and the second gives the fraction of the final user's impact potential required to balance renewal. At a resource level that is not an exit threshold, this fractional final user is only a way of expressing sustainable pressure in participation units; it is not a prediction that the actor is actually partially active. It represents a partially active actor only when the curves meet at that actor's threshold (see Supplementary material for a graphical explanation of the role of the marginal user).

The long-run equilibrium (proof in SM) then is the intersection (Fig. 2C)

\begin{equation}
P(y^*)=I(y^*)
\label{eq:main14}
\end{equation}

A crossing on a horizontal part of \(P\) means that all participating actors are fully active. A crossing on a vertical part of P identifies a marginal actor, and the distance from the lower endpoint to the intersection, divided by the segment's total length, gives that actor's fraction of maximum activity. On its feasible domain, \(P\) is nondecreasing and \(I\) is strictly decreasing; under the stated boundary and positivity conditions, their positive intersection is unique.

When all users share the same threshold and are otherwise identical, the participation curve becomes a single vertical segment and total harvest reduces to
\begin{equation}
\mathcal{H}(y)=y\sum_{i=1}^{N}u_i=Ny\langle u\rangle,
\label{eq:main15}
\end{equation}
i.e. the conventional homogeneous-user model where user behavior is the number of active users or their mean effort.

The same attractor also generates an income distribution (Fig. 2D). In dimensional terms, actor income is harvesting income plus outside-option income. Under the nondimensionalization above, the common income scale (i.e. the numeraire)  is \(pKr\), and individual income becomes

\begin{equation}
V_i=pKr \left( y u_i+\theta_i(\bar{u}_i-u_i) \right).
\label{eq:main16}
\end{equation}

\section{From field heterogeneity to model quantities}

Social mechanisms can enter the framework through both actor characteristics and the structure of the value function. Health, gendered obligations, parental responsibilities, and access to capital can jointly shape feasible outside opportunities \(w_i\), harvesting efficiency \(q_i\), and available effort \(\bar{e}_i\). In the baseline model these determine \(\theta_i\) and \(\bar{u}_i\). Identity, social recognition, and institutional expectations can additionally change the benefits or costs associated with particular activity levels. The framework therefore provides a common language for representing context-specific mechanisms without assuming that their effects are universal or reducible to observed income. The baseline analysis identifies the consequences of the resulting threshold-impact structure; extensions can make additional mechanisms explicit (Supplementary Materials, section S2).

This is why exit-probability data are useful. Interview and livelihood surveys, as shown in figure 1,  already ask whether resource users would leave a declining fishery, what alternatives they have, what gear and effort they use, and what constraints limit mobility or compliance \citep{ref3,ref4}. Such data do not need to reveal pure preferences. They need only to recover when harvesting remains attractive and how much pressure active users can exert. In a fully empirical application, the marginal distributions and dependencies could be estimated with regressions, structural models, linked dependencies (copulas), Bayesian networks, or other approaches (Supplementary Materials, section S2). For the present framework, the essential point is that commonly measured field variables can be mapped onto the distributions that determine the attractor of the couples social-ecological system.

\section{How distributional structure changes resource outcomes}

\begin{figure*}[tbp]
\centering
\includegraphics[width=\textwidth]{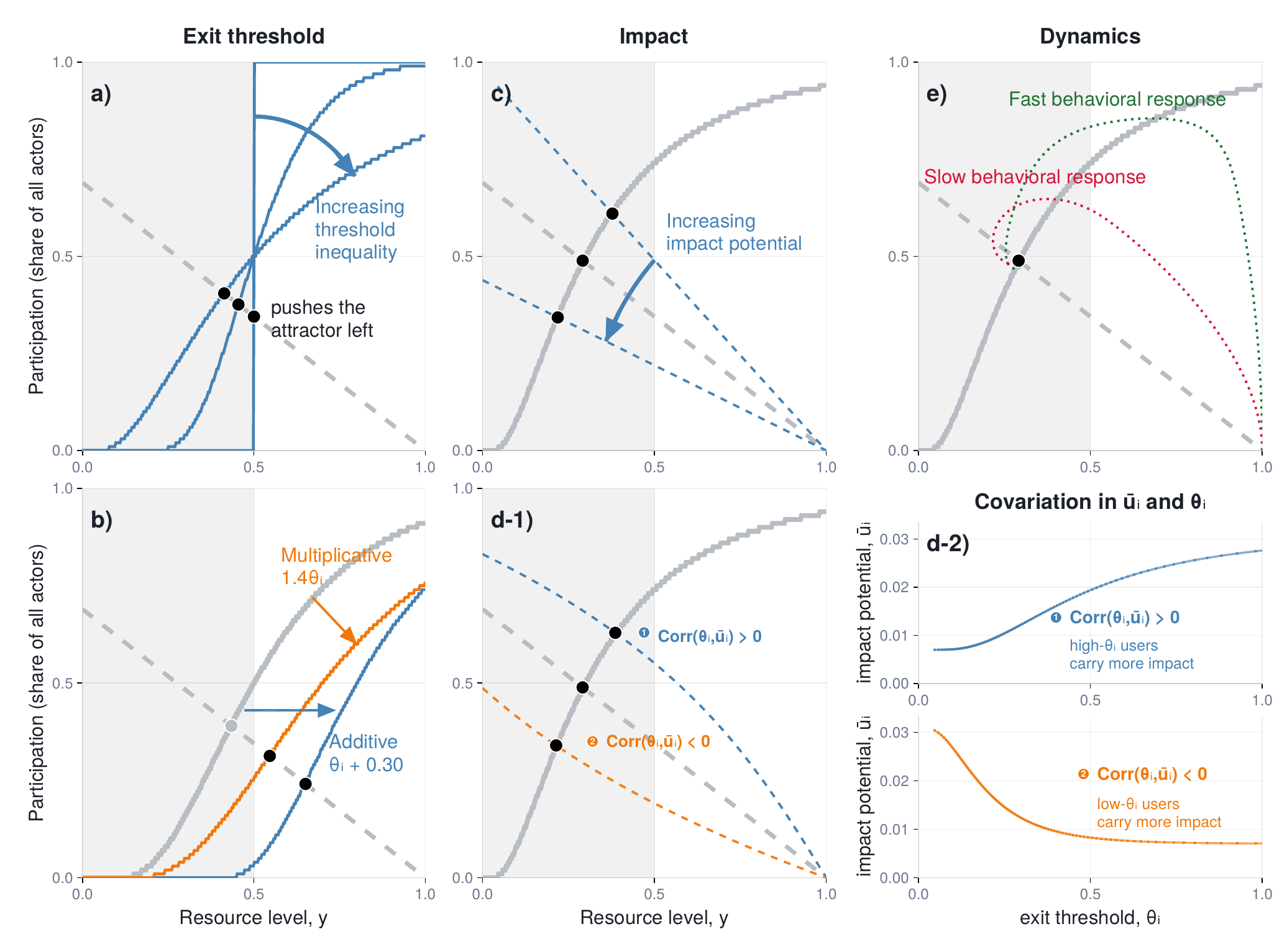}
\caption{Impact of distributional structure on resource outcomes. Solid curves show cumulative user participation with increasing resource level; dashed curves show the participation required to balance ecological renewal; intersections mark attractors. (a) Greater inequality in exit thresholds can increase the share of low-threshold users who remain active as the resource declines, pushing the attractor toward lower resource levels. (b) A higher average exit threshold reduces participation at a given resource level and moves the attractor right. (c) Increasing impact potential moves the sustainable-participation curve downward and can pull the attractor toward lower resource levels even if the participation curve is unchanged. (d) The covariance between exit thresholds and impact potential determines which users remain powerful as the resource declines: pressure is dampened when high-impact users also have high thresholds, but amplified when low-threshold users carry high impact. The right-hand panels illustrate these two orderings as relationships between exit threshold and impact potential. (e) Behavioral response rates affect transient dynamics around the same geometry: faster adjustment can generate overshoot or large excursions, whereas slower adjustment can dampen movement.}
\label{fig:main3}
\end{figure*}

Figure 3 illustrates why average conditions are not sufficient to characterize the attractor. Each panel changes one aspect of the relational-variable distributions while keeping the basic geometry the same: the solid curve gives cumulative user participation, the dashed curve gives sustainable participation, and their crossing determines the attractor.

The first mechanism is the shape of the threshold distribution. In Fig. 3a, the median exit threshold is unchanged, but the illustrated lognormal thresholds become more widely dispersed. More users are then concentrated at low thresholds, so they remain active even when the resource declines. This pushes the attractor left, toward lower resource levels. The case with the vertical line is the traditional representative actor case. In Fig. 3b, the whole threshold distribution shifts right, e.g. due to economic development and better alternative income opportunities. Users require higher resource levels before harvesting remains worthwhile, participation falls at any given resource level, and the attractor moves right which reduces pressure on the resource. These two panels distinguish two effects that are easily conflated: changing the dispersion of thresholds is not the same as changing their average level.

The second mechanism is the distribution of impact potential. The impact curve does not only depend on how many users remain active, but on how much pressure those users can exert. Figure 3c shows increasing impact potential moves the sustainable-participation curve downward and shifts the attractor left, toward a lower resource level. More generally, a small number of high-impact users can dominate aggregate pressure. Mean effort or mean catchability may therefore miss the part of the distribution that matters most: the upper tail of impact potential among users who remain active.

The third mechanism is the ordering between thresholds and impacts. The attractor is not determined by the marginal distribution of thresholds alone, or by the marginal distribution of impact potentials alone, but by which thresholds are paired with which impacts. Figure 3d contrasts two cases with opposite covariance. If high-threshold users also carry more impact (blue dashed curve), much of that pressure exits earlier as the resource declines. If low-threshold users carry more impact (orange dashed curve), the most persistent users are also the most powerful extractors, and the attractor moves left. Covariance between exit thresholds and impact potentials is therefore one expression of a broader ordering problem: who remains active at each resource level, and how much pressure do those users exert?

The same ordering helps explain why communities with similar averages can have different futures. Two villages, sectors, or management units may have similar mean income, mean gear ownership, mean effort, and mean resource condition, yet respond differently to the same policy. In one, users may be clustered near the attractor, so a small intervention causes abrupt entry or exit. In another, thresholds may be widely spread, producing a smoother response. In a third, most users may have low impact, but a few high-potential users may determine aggregate pressure. Social groups can also occupy different regions of threshold-impact space, so that gender, wealth, residence, or political recognition become visible as positions that shape participation, pressure, and benefit capture.

Development transitions can be read in the same geometry. Early development may raise harvesting efficiency through capital, ice, engines, roads, market access, or better information before it raises secure alternatives outside the resource. Later development may raise wages, mobility, education, or social protection and therefore increase exit. Whether development first worsens or relieves pressure depends on which parts of the distribution move first, and for whom. Because the exit threshold scales with outside opportunity divided by harvesting efficiency, whereas impact potential scales with harvesting efficiency, rapid efficiency gains among high-opportunity actors can switch the ordering of incentives: actors who appear most able to leave may become less likely to do so if technology makes harvesting profitable at lower stock levels. The Supplementary Materials provide a derivation of  this incentive-switch condition.

Finally, Fig. 3e shows that the geometry is also dynamic. The same attractor can be approached differently depending on how quickly users adjust effort relative to ecological renewal. A fast behavioral response (high \(\alpha_i\)) can produce overshoot or large excursions before the system settles, whereas a slower response can dampen those movements. Robustness is therefore not only a property of the final crossing. It depends on the shape of the trajectories  near the attractor, the density of users around that point, the impact potential of those users, and the rate at which participation changes. These features are difficult to see in an average-user model, because the distributional structure that may create sensitivity to change is not captured.

\begin{figure*}[p]
\centering
\captionsetup{font=footnotesize}
\includegraphics[width=\textwidth,height=0.75\textheight,keepaspectratio]{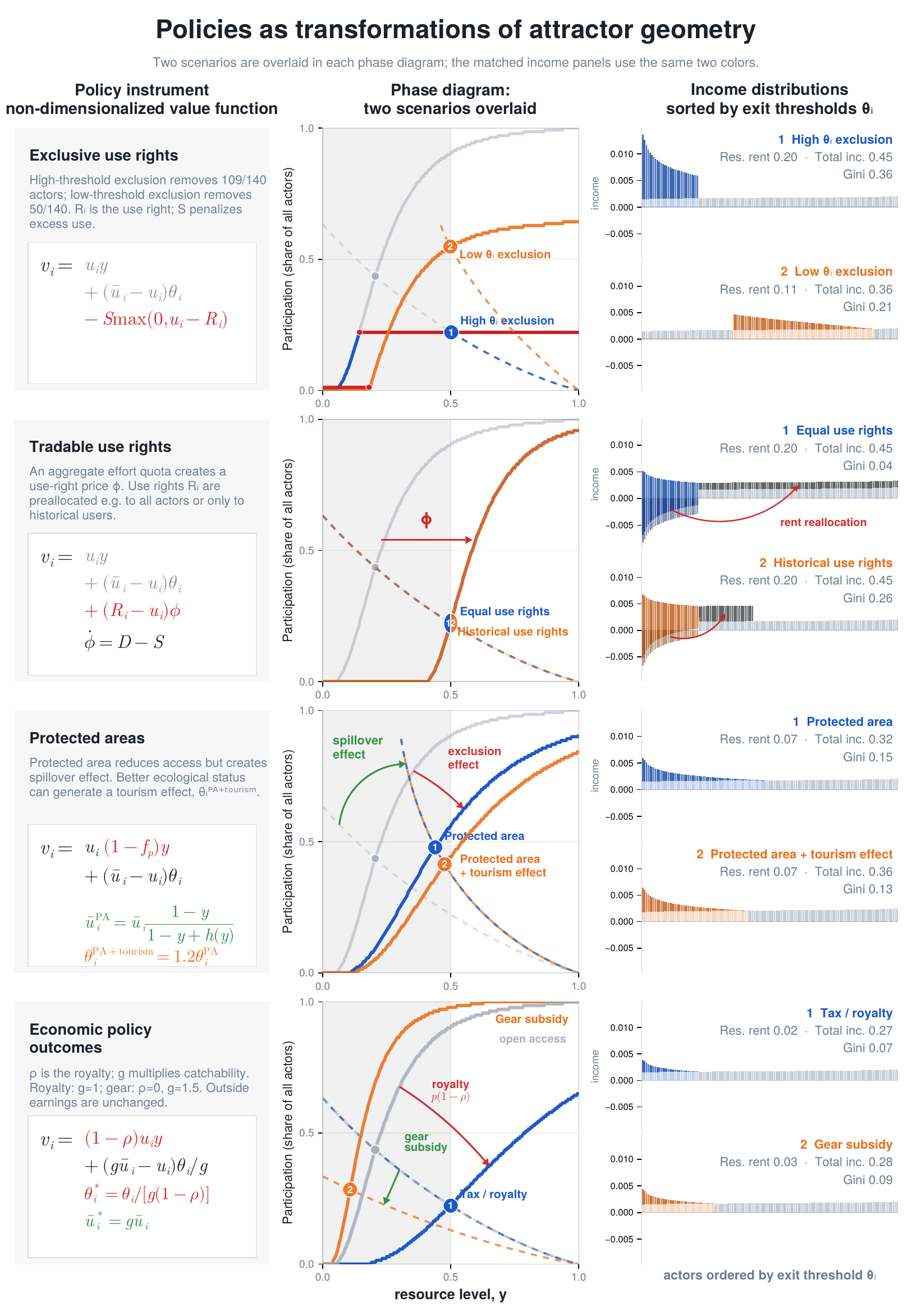}
\caption{Policies transform thresholds, impacts, access, and rents. Each row uses the same 140 actors, with deterministic ordered-quantile thresholds and reverse-ordered impact potentials. Grey shows open access; blue and orange distinguish scenarios. Left, non-dimensionalized actor value functions; middle, participation (solid), sustainable participation (dashed), and simulated attractors; right, income levels for the same actors ordered by baseline exit threshold. Resource rent is retained harvest revenue minus forgone outside earnings, before rights transfers; total income is total actor income, not net social surplus. Darker bars show resource rent, lighter bars opportunity cost, and grey bars actual outside earnings; rights transfers are shown separately. Exclusive rights exclude 109 high-threshold or 50 low-threshold actors. Tradable effort rights share a quota of 0.5 equally among all actors or equally among historical harvesters. Protected areas close half the habitat at mobility 0.3, with or without a 20\% tourism effect on outside opportunities. The economic scenarios compare a 71.2\% royalty and a 50\% catchability increase, which both raises impact potential and lowers thresholds. Royalty receipts accrue to the state without redistribution; gear financing is not modeled. Exclusion, tradable-rights, and royalty scenarios approach \(y=0.5\); the protected-area and gear examples are mechanism comparisons, not matched-stock comparisons. Numerical endpoints and convergence diagnostics are reported in Supplementary Table S1.}
\label{fig:main4}
\end{figure*}

\section{Policy instruments as transformations of distributions}

The open-access geometry provides a common baseline for policy comparison. Figure 4 is read from left to right: the left column shows how each intervention changes the value function, access, exit thresholds, or impact potentials; the middle column shows the resulting participation and sustainable-participation curves relative to the grey open-access baseline; and the right column shows the corresponding income distribution. Policies act through four channels: changing exit thresholds \(\theta_i\) and thus participation; changing impact potentials \(\bar{u}_i\) and thus sustainable participation; restricting access; or redistributing income without necessarily changing the attractor. Full implementations are provided in the Supplementary Materials. The exclusion, tradable-rights, and royalty examples target resource levels near \(y=0.5\), the maximum-sustainable-yield benchmark for the baseline logistic resource. Protected-area and gear examples instead compare mechanisms and are not matched to that same ecological target.

Use rights \(R_i\) are actor-specific rights to resource use, specified as effort limits or catch quotas. An effort right constrains use by \(u_i\leq R_i\). In scaled catch units, catch is \(yu_i\) and the constraint is \(yu_i\leq R_i\), so allowable effort depends on resource density. In either case, \(Q=\sum_iR_i\) is the aggregate control.

Exclusive use rights, top row. In the top-left panel of Fig. 4, actors exceeding their assigned right \(R_i\) face an expected per-unit sanction \(S\). Harvesting above the level associated with  the right, induces a marginal return of  \(y-\theta_i-S\). Because \(0\leq y\leq1\) and \(\theta_i\geq0\), \(S\geq1\) makes violation non-profitable for every actor at every resource level: the expected sanction is at least as large as the highest possible gross return from harvesting a pristine resource (e.g. a complete fishery closure). Setting \(R_i=0\), on the other hand,  effectively excludes a specific actor. Rule partial compliance can be studied by using S<1 but is not part of our study.

In the middle panel, both blue and orange policies reach resource levels near \(y=0.5\) but exclude different parts of the threshold-impact distribution. High-threshold exclusion, in blue, excludes 109 of 140 actors who would otherwise exit relatively early as the resource declines. Low-threshold exclusion, in orange, excludes 50 of 140 actors who would otherwise remain active at low resource levels. Because excluded actors also carry impact potentials \(\bar{u}_i\)exclusion can change both the solid participation and dashed sustainable-participation curves. These are approximately matched-stock comparisons, not comparisons at an equal number of excluded actors.

The income panels show that similar resource outcomes can have very different distributional consequences. High-threshold exclusion produces resource rent of 0.200, total actor income of 0.448, and a Gini coefficient of 0.364; low-threshold exclusion produces 0.111, 0.358, and 0.208, respectively. An access policy therefore cannot be evaluated from the number excluded alone: who is excluded determines participation, resource rent, total income, and inequality.

Tradable use rights, second row. Tradable rights retain aggregate control \(Q\) but allow actors to exchange initial allocations. For effort rights, the transfer term in Fig. 4 is \(\phi(R_i-u_i)\); for catch rights, it is \(\phi(R_i-yu_i)\). Actors above their allocation buy rights; those below it receive rent from selling or leasing unused rights. The rights price adjusts to excess demand,  i.e.  \(\dot{\phi}=\mathcal{D}-\mathcal{S}_R\), where \(\mathcal{D}\) and \(\mathcal{S}_R\) are aggregate demand and supply (see supplementary material).

For effort rights, marginal harvesting return becomes \(y-\theta_i-\phi\), equivalent to the effective exit threshold \(\theta_i^{\phi}=\theta_i+\phi.\) As rights become scarce, the price of use rights \(\phi\) rises and shifts the participation curve right. Under frictionless trade, aggregate control and the rights price determine the attractor, while initial allocation determines who receives scarcity rent. Equal and historical-use allocations therefore produce identical curves and overlapping attractors in the middle panel.

The income panels reveal the distributional consequence hidden by this geometric equivalence. Both allocations produce resource rent of 0.200 before rights transfers and total actor income of 0.447. Equal allocation gives a Gini coefficient of 0.044, whereas historical-use allocation raises it to 0.255, an approximately 5.8-fold increase. Under frictionless trade, historical allocation can therefore concentrate gains without additional ecological benefit or total actor income. Aggregate control determines the resource outcome while initial allocation determines who receives the rents.

Protected areas, third row. A protected area combines access and ecological effects. Closing a fraction \(f_p\) of the resource reduces the area accessible to harvesting. Under the proportional representation used here, the harvesting incentive becomes \((1-f_p)y-\theta_i\), equivalent to the effective threshold
\begin{equation}
\theta_i^{PA}=\frac{\theta_i}{1-f_p}.
\label{eq:main17}
\end{equation}
This raises exit thresholds and shifts the participation curve right, as shown by the red arrow in the middle panel.

Spillover from the unharvested area adds renewal to the exploited area. To express the resulting equilibrium against the ordinary replacement pressure, we use the ecological pressure-equivalent impact potential
\begin{equation}
\bar{u}_i^{PA}(y)=\kappa(y)\bar{u}_i,\qquad \kappa(y)=\frac{1-y}{1-y+h(y)},
\label{eq:main18}
\end{equation}
where \(h(y)\) is the spillover contribution relative to intrinsic renewal (Supplementary Materials, section S6.4). Physical use balances renewal when \(\sum_i u_i=1-y+h(y)\); multiplying by \(\kappa(y)\) recovers the same equilibrium against the target \(1-y\). More participation is therefore required to balance renewal, bending the dashed curve upward as shown by the green arrow. This transformation rescales ecological pressure, not the actors' physical time or gear endowments; income is calculated from physical use and the original effort endowments.

The blue scenario combines access and spillover effects. The orange scenario also adds tourism or another alternative income source by increasing baseline exit thresholds by 20\%, \(\theta_i\mapsto1.2\theta_i\), before applying the same access transformation. Adding tourism raises resource density from 0.439 to 0.476 and total actor income from 0.321 to 0.365, while reducing Gini from 0.154 to 0.132. Resource rent changes from 0.074 to 0.068. Rent is harvest revenue net of the outside earnings forgone by harvesting, not gross harvest revenue.

Incentive-based policies, bottom row. A tax or royalty reduces the retained resource price from \(p\) to \(p(1-\rho)\). The exit threshold becomes
\begin{equation}
\theta_i^{\rho}=\frac{w_i}{p(1-\rho)q_iK}=\frac{\theta_i}{1-\rho}.
\label{eq:main19}
\end{equation}
The royalty raises exit thresholds and shifts the participation curve right. In Fig. 4, a royalty of approximately 71.2\% is chosen so that the blue curves intersect near \(y=0.5\). Outside earnings remain unchanged; royalty receipts accrue to the state and are not returned to actors.

A gear subsidy increasing catchability from \(q_i\) to \(q_i^{s}>q_i\) raises impact potential:
\begin{equation}
\bar{u}_i^{s}=\frac{q_i^{s}\bar{e}_i}{r}.
\label{eq:main20}
\end{equation}
Greater impact potential means fewer full-user equivalents are required to balance renewal, shifting the dashed sustainable-participation curve downward. A literal catchability subsidy also lowers the exit threshold,
\begin{equation}
\theta_i^{s}=\frac{w_i}{pq_i^{s}K},
\label{eq:main21}
\end{equation}
and shifts the participation curve left. The orange scenario in Fig. 4 increases catchability by 50\%, so impact potentials are multiplied by 1.5 and exit thresholds divided by 1.5. It therefore changes both channels, rather than isolating impact potential. Outside earnings at zero harvesting are unchanged. The resulting attractor lies at a substantially lower resource level.

The royalty case produces resource rent of 0.022, total actor income of 0.269, and a Gini coefficient of 0.073. State receipts of 0.178 are recorded separately; including these receipts in the income calculation yields 0.447, although they only increase actors' actual incomes if redistributed. Without redistribution, actor income is below the open-access value of 0.309. The gear case produces resource rent of 0.031, total actor income of 0.278, and a Gini coefficient of 0.090. Resource densities differ sharply: 0.500 under the royalty versus 0.107 under improved gear. These are distinct ecological and distributional outcomes, not equivalent conservation targets.

Seasonal restrictions have the opposite capacity effect to gear subsidies. Reducing available harvesting effort \(\bar{e}_i\) lowers impact potential,
\begin{equation}
\bar{e}_i^{R}<\bar{e}_i \qquad \text{and} \qquad \bar{u}_i^{R}=\frac{q_i\bar{e}_i^{R}}{r}<\bar{u}_i
\label{eq:main22}
\end{equation}
and shifts the sustainable-participation curve upward. If taxes, subsidies, restrictions, tourism opportunities, or other incentives reach only particular socioeconomic groups, the curves shift non-uniformly and can change shape and ordering, as in the covariance cases in Fig. 3d, with potentially large effects on the attractor, total income, and inequality.

The income panels in Fig. 4 report actors' income in the same baseline units \(pKr\), not net social surplus. Resource rent is retained harvest revenue minus the outside earnings forgone by harvesting, before use-right transfers. Total actor income is retained harvest revenue plus actual outside earnings plus net rights transfers. Rights transfers sum to zero at market clearing and determine who receives the rents. Unrecycled state receipts are excluded from actor income and its Gini. The gear scenario represents improved catchability, not a cash subsidy added to actor income. Finally, financing, enforcement costs, and external costs or benefits are not included. The comparison therefore distinguishes total actor income, rent allocation, and inequality without equating income with a full social cost-benefit measure.

\FloatBarrier

\section{Discussion}

The contribution of this framework is to place socio-economic heterogeneity in the same representation as ecological dynamics. By reducing actors to dimensionless exit thresholds and impact potentials, field-measurable differences among users can be carried through to resource attractors, participation, and distributional outcomes. The framework replaces the representative actor with an ordered distribution whose positions retain a social interpretation.

The framework also suggests what should be measured. Existing studies already show that outside opportunities, assets, mobility, and readiness to exit vary widely among resource users \citep{ref3,ref4}. Surveys should therefore attempt to  estimate the threshold distribution, the impact-potential distribution, and the social attributes attached to different aspects  of those distributions. The lower tail of the threshold distribution, the upper tail of the impact distribution, and the clustering of users near the attractor may be more informative for governance than mean profitability (Fig. 3). This does not require abandoning rich empirical description. It provides a way to translate that description into a system-level object.

For policy, the central implication is that interventions should consider both aggregate outcomes and the distributions they create. Rights-based fisheries illustrate why reallocation between stakeholder groups must be distinguished from inequality within them: payments can shift toward quota owners even as inequality among workers and vessel owners declines, while quota consolidation can concentrate access \citep{ref28,ref29,ref30}. Similar dynamics occur in groundwater systems, where access to capital and technology can allow some users to intensify extraction while others lose viability and exit \citep{ref31}. Forest commons research likewise shows that inequalities interact with institutions to shape collective outcomes \citep{ref32}. Protected areas and other conservation interventions may improve ecological indicators while imposing uneven costs or benefits across user groups, and support for such interventions depends strongly on perceived fairness, legitimacy, and governance quality \citep{ref33}. A policy that improves a stock indicator can therefore still fail if it concentrates costs among actors least able to comply or reallocates benefits toward those with the greatest bargaining power. Conversely, a policy that appears less efficient in a narrow aggregate sense may prove more robust if it avoids abrupt participation shifts, distributes benefits more broadly, or preserves legitimacy.

The framework allows these effects on participation, income, and inequality to be compared. The representation also provides a way to compare cases without erasing context. A key lesson from commons research is that institutions do not operate independently of the social and ecological settings in which they are embedded \citep{ref2,ref34}. Local histories determine distributions of livelihood options, and institutions determine how policy transforms them.  Scaling variables in terms of  thresholds and impact potentials enables cases to  be placed in the same conceptual space. Empirical studies from different contexts   can be compared in terms of the distributional impacts of policy interventions and help explain why they may produce different attractors.

The theoretical contribution of the framework is to identify how distributional structure enters into ecological processes  and policy incidence independently of any particular  population. The formal results do not depend on assuming any particular shape for these distributions. Importantly, outcomes also depend on how actor characteristics are combined: whether actors with high impact potentials have high or low exit thresholds can change the results, even when the overall distributions of both characteristics remain identical (Supplementary Materials, section S3). The minimal ecological and behavioral specification makes this mechanism analytically transparent. Real systems also include age structure, spatial movement, seasonality, debt, institutions, social norms, conflict, enforcement, and learning \citep{ref2,ref13,ref14,ref15,ref16,ref17,ref35}. Such processes can be introduced through value functions, constraints, and state variables where they are central, but their consequences must be derived explicitly. Some may preserve the fixed-threshold construction, whereas others may generate activity-dependent thresholds or additional dynamics. Empirical applications can then estimate context-specific inputs and test the relevant assumptions to develop more robust policy interventions.

\subsection*{Acknowledgements}

We thank colleagues who have commented on previous versions of the manuscript: Simon Levin, Stephen Polasky, Robert Blasiak, Josh Cinner, Xavier Basurto, Helmut Hillebrand and Marten Scheffer.

\subsection*{Contribution}

J.M.A. and J.N. contributed equally to the development of the concept. J.N. led the writing and code development. J.N. and J.M.A. equally contributed to the analysis and insights. Corresponding author: jon.norberg@su.se

\subsection*{Funding}

The Behavior, Economics and Nature (BEN) program at the Beijer Institute of Ecological Economics facilitated this work.

\subsection*{Competing interests}

No competing interests

\subsection*{Data, code, and materials availability}

All code for running the model and producing the figures of this manuscript including an online version of the model for exploration is available on github: \url{https://github.com/zahachtah/SED}.

\subsection*{AI use}

All research and first draft where done by the authors. We then used AI to improve readability of text and check math and code for possible inconsistencies.

\FloatBarrier


\clearpage
\setcounter{section}{0}
\setcounter{subsection}{0}
\setcounter{equation}{0}
\setcounter{figure}{0}
\setcounter{table}{0}
\renewcommand{\thesection}{S\arabic{section}}
\renewcommand{\thesubsection}{S\arabic{section}.\arabic{subsection}}
\renewcommand{\theequation}{S\arabic{equation}}
\renewcommand{\thefigure}{S\arabic{figure}}
\renewcommand{\thetable}{S\arabic{table}}
\renewcommand{\theHsection}{supp.\arabic{section}}
\renewcommand{\theHsubsection}{supp.\arabic{section}.\arabic{subsection}}
\renewcommand{\theHequation}{supp.\arabic{equation}}
\renewcommand{\theHfigure}{supp.\arabic{figure}}
\renewcommand{\theHtable}{supp.\arabic{table}}
\addtocontents{toc}{\protect\setcounter{tocdepth}{2}}
\pdfbookmark[0]{Supplementary materials}{supplementary-materials}

\begin{center}
    {\Large\bfseries Supplementary Materials}\par
    \medskip
    {\large\itshape Who exits, who extracts, who gains:\\
    A distributional geometry for governing the commons}\par
    \medskip
    Jon Norberg and John M. Anderies
\end{center}
\begingroup
\footnotesize
\setlength{\parskip}{0pt}
\makeatletter
\renewcommand{\l@section}[2]{%
    \addvspace{3pt}\@dottedtocline{1}{0em}{2.4em}{\bfseries #1}{#2}}
\renewcommand{\l@subsection}{\@dottedtocline{2}{1.5em}{3.2em}}
\makeatother
\tableofcontents
\endgroup
\clearpage
\section{Non-dimensionalization and the full dynamical model}
\label{sec:nondimensionalization}

Non-dimensionalization replaces empirical units with ratios built from
carrying capacity, renewal rate, price, and harvesting efficiency. The ecological and
behavioral assumptions are unchanged. We first derive the stock and effort
equations, then the common income scale. Dimensional parameters are constant
throughout this derivation. As in the manuscript, \(x\) is dimensional stock,
\(a_i\) is the dimensional behavioral response coefficient, and
\(\alpha_i\) is its nondimensional counterpart.

\subsection{Dimensional model}

Let \(x\) be renewable-resource stock, \(K\) carrying capacity, and \(r\) the
intrinsic renewal rate. Actor \(i\) allocates effort \(e_i\) to harvesting,
where \(q_i\) is harvesting efficiency. The stock equation is
\begin{equation}
    \frac{\dd x}{\dd t}
    =
    r x\left(1-\frac{x}{K}\right)
    -
    x\sum_{i=1}^{N}q_i e_i.
    \label{eq:stock_dimensional_sm}
\end{equation}

Each actor has effort endowment \(\bar e_i\). Effort not used for harvesting
earns outside return \(w_i\), while harvested output earns resource price
\(p\). Dimensional actor income is
\begin{equation}
    V_i(e_i,x)
    =
    p q_i x e_i
    +
    w_i(\bar e_i-e_i),
    \label{eq:value_dimensional_sm}
\end{equation}
with marginal harvesting return
\begin{equation}
    \frac{\partial V_i}{\partial e_i}
    =
    p q_i x-w_i.
    \label{eq:marginal_value_sm}
\end{equation}
Effort adjusts in the direction of this return difference at dimensional rate
\(a_i\):
\begin{equation}
    \frac{\dd e_i}{\dd t}
    =
    a_i(pq_i x-w_i),
    \qquad
    0\leq e_i\leq\bar e_i.
    \label{eq:effort_dimensional_sm}
\end{equation}

\subsection{Step-by-step non-dimensionalization}

Define resource density, ecological time, and actor pressure as
\begin{equation}
    y=\frac{x}{K},
    \qquad
    \tau=rt,
    \qquad
    u_i=\frac{q_i e_i}{r}.
    \label{eq:scaling_sm}
\end{equation}
Equivalently, \(x=Ky\), \(t=\tau/r\), and \(e_i=ru_i/q_i\).
The scales \(K\), \(1/r\), and \(r/q_i\) have the units of stock, time, and
actor \(i\)'s effort, respectively. In particular, \(q_i e_i\) and \(r\)
both have units of inverse time, so their ratio is dimensionless.
Thus \(y\in[0,1]\), one unit of \(\tau\) is one intrinsic renewal time, and
\(u_i\) measures actor \(i\)'s realized extraction pressure relative to the
resource renewal rate. No averaging over actors is involved.

\paragraph{Resource stock and ecological time.}
First substitute \(x=Ky\) into \cref{eq:stock_dimensional_sm}, keeping
dimensional time \(t\):
\begin{equation}
    K\frac{\dd y}{\dd t}
    =
    rKy\left(1-\frac{Ky}{K}\right)
    -Ky\sum_{i=1}^{N}q_i e_i.
    \label{eq:stock_rescaling_sm}
\end{equation}
Cancelling \(K\) leaves
\(\dd y/\dd t=ry(1-y)-y\sum_i q_i e_i\).
Next, the time transformation \(\tau=rt\) gives the chain-rule identity
\begin{equation}
    \frac{\dd y}{\dd t}
    =
    \frac{\dd y}{\dd\tau}\frac{\dd\tau}{\dd t}
    =
    r\frac{\dd y}{\dd\tau}.
    \label{eq:time_chain_rule_sm}
\end{equation}
Substitution therefore gives
\begin{equation}
    r\frac{\dd y}{\dd\tau}
    =ry(1-y)-y\sum_{i=1}^{N}q_i e_i.
    \label{eq:stock_time_rescaling_sm}
\end{equation}
Dividing through by \(r\), and then substituting \(u_i=q_i e_i/r\), yields
\begin{align}
    \frac{\dd y}{\dd\tau}
    &=
    y(1-y)-y\sum_{i=1}^{N}\frac{q_i e_i}{r}
    \nonumber\\
    &=
    y\left(1-y-\sum_{i=1}^{N}u_i\right).
    \label{eq:stock_nondim_sm}
\end{align}

\paragraph{Actor effort and response rate.}
The effort transformation and the time transformation must both be included
when differentiating. Since \(e_i=ru_i/q_i\),
\begin{equation}
    \frac{\dd e_i}{\dd t}
    =
    \frac{\dd e_i}{\dd\tau}\frac{\dd\tau}{\dd t}
    =
    \left(\frac{r}{q_i}\frac{\dd u_i}{\dd\tau}\right)r
    =
    \frac{r^2}{q_i}\frac{\dd u_i}{\dd\tau}.
    \label{eq:effort_chain_rule_sm}
\end{equation}
Using this identity and \(x=Ky\) in
\cref{eq:effort_dimensional_sm} gives
\begin{align}
    \frac{r^2}{q_i}\frac{\dd u_i}{\dd\tau}
    &=a_i(pq_i Ky-w_i)
    \nonumber\\
    &=a_i p q_i K
    \left(y-\frac{w_i}{p q_i K}\right).
    \label{eq:effort_substitution_sm}
\end{align}
Multiplying through by \(q_i/r^2\) then yields
\begin{align}
    \frac{\dd u_i}{\dd\tau}
    &=
    \frac{q_i}{r^2}\frac{\dd e_i}{\dd t}
    \nonumber\\
    &=
    \frac{a_i pKq_i^2}{r^2}
    \left(
        y-\frac{w_i}{p q_i K}
    \right).
    \label{eq:effort_rescaling_sm}
\end{align}
The effort bounds transform in the same way:
\[
    0\leq e_i\leq\bar e_i
    \quad\Longleftrightarrow\quad
    0\leq u_i\leq\frac{q_i\bar e_i}{r}.
\]
This identifies the three dimensionless actor quantities:
\begin{align}
    \theta_i
    &=
    \frac{w_i}{p q_i K},
    &&
    \text{exit threshold},
    \label{eq:exit_threshold_sm}
    \\
    \bar u_i
    &=
    \frac{q_i\bar e_i}{r},
    &&
    \text{impact potential},
    \label{eq:impact_potential_sm}
    \\
    \alpha_i
    &=
    \frac{a_i pKq_i^2}{r^2},
    &&
    \text{behavioral response rate relative to renewal}.
    \label{eq:response_rate_sm}
\end{align}
All three quantities are dimensionless:
\(w_i\) and \(p q_i K\) are returns per unit effort, \(q_i\bar e_i\)
and \(r\) are rates, and the response coefficient in
\cref{eq:effort_rescaling_sm} converts the dimensionless incentive gap into
a change in \(u_i\) per unit of \(\tau\).

Unless stated otherwise, the common domain and positivity assumptions are
\begin{equation}
    N\in\mathbb{N}_{>0},\quad
    K,r,p,q_i,a_i>0,\quad
    w_i\geq0,\quad
    \bar e_i\geq0,\quad
    0\leq x\leq K,\quad
    0\leq e_i\leq\bar e_i.
    \label{eq:domains_sm}
\end{equation}
Consequently \(y\in[0,1]\), \(\theta_i\geq0\), \(\bar u_i\geq0\), and
\(\alpha_i>0\). Results that divide by \(\bar u_i\), including fractional
participation by a marginal actor, additionally assume \(\bar u_i>0\) for that
actor.

The full nondimensional model is therefore
\begin{align}
    \frac{\dd u_i}{\dd\tau}
    &=
    \alpha_i(y-\theta_i),
    &
    0\leq u_i\leq\bar u_i,
    \qquad i=1,\ldots,N,
    \label{eq:effort_nondim_sm}
    \\
    \frac{\dd y}{\dd\tau}
    &=
    y\left(1-y-\sum_{i=1}^{N}u_i\right).
    \label{eq:full_resource_nondim_sm}
\end{align}
These are projected effort dynamics: at \(u_i=0\), negative effort motion
is set to zero, and at \(u_i=\bar u_i\), positive effort motion is set to
zero. For \(\bar u_i=0\), effort remains zero. The positive change of units
preserves the original effort bounds and this boundary rule.

The exit threshold \(\theta_i\) is measured in units of nondimensional resource
density. Actor \(i\) moves toward higher use when \(y>\theta_i\), is indifferent
when \(y=\theta_i\), and moves toward zero use when \(y<\theta_i\). Thresholds
need not lie in \([0,1]\): an actor with \(\theta_i>1\) prefers the outside
option throughout the feasible resource domain. The impact potential
\(\bar u_i\) is an upper bound rather than current pressure and
need not be below one. The response rate \(\alpha_i\) governs the speed of
adjustment relative to renewal; for strictly positive response rates it does
not change the baseline equilibrium conditions. Thus different dimensional
systems with the same \((\theta_i,\bar u_i,\alpha_i)\) have the same
nondimensional dynamics when initialized at the same \((u_i,y)\).

\subsection{Income in nondimensional units}

The common income scale is \(pKr\): \(pK\) is the value of the resource
stock at carrying capacity, and multiplication by \(r\) gives an income
flow. Substituting \(x=Ky\) and \(e_i=ru_i/q_i\) into
\cref{eq:value_dimensional_sm} and dividing by this positive numeraire gives
\begin{align}
    v_i:=\frac{V_i}{pKr}
    &=
    \frac{p q_i(Ky)(ru_i/q_i)
    +w_i(\bar e_i-ru_i/q_i)}{pKr}
    \nonumber\\
    &=
    u_i y+
    \left(\frac{q_i\bar e_i}{r}-u_i\right)
    \frac{w_i}{p q_i K}
    \nonumber\\
    &=u_i y+(\bar u_i-u_i)\theta_i.
    \label{eq:value_nondimensional_sm}
\end{align}
The first term is harvest revenue and the second is outside-option income.
Resource rent is harvest revenue minus the outside earnings forgone by
harvesting, not harvest revenue alone. The decomposition under policies is
given in \cref{eq:income_rent_decomposition_sm}.
Dividing all incomes by the same positive constant preserves actor rankings
and relative inequality. Nondimensional incomes express earnings relative to
the resource's value and renewal rate, allowing comparisons on that common
scale; they do not imply equal monetary purchasing power across contexts.
Dimensional values are recovered by multiplying by \(pKr\).
\clearpage
\section{From empirical heterogeneity to model inputs}
\label{sec:empirical_mapping}

Social differences enter the model through outside opportunities, harvesting
efficiency, and available effort. Gender, health, parental and other care
responsibilities, education, assets, credit, networks, tenure, and political
recognition can affect each of these quantities. The relationships must be
estimated for the system being studied; no social attribute is assigned a
universal effect on exit thresholds or impact potentials.

Livelihood and resource-use studies already collect many of the relevant
observations. Surveys can ask whether users would continue harvesting under
specified declines in catch or stock, alongside questions about alternatives,
household constraints, gear, effort, and market access. Cinner et al. showed that
readiness to exit a declining fishery varied systematically with household
material conditions and occupational diversity (main-text ref.~3), and later
studies document multiscale, gendered, and livelihood-specific constraints on
exit and resource dependence (main-text refs.~4, 6, 31, and 34). These
observations can be translated into the joint distribution of
\((\theta_i,\bar u_i)\), while retaining the social attributes associated with
each actor. The procedure below describes that translation; the examples are
illustrative, not fitted empirical cases.

\subsection{The dimensional quantities to estimate}

Let \(Z_i\) collect measured social and household attributes for actor \(i\),
and let \(C_i\) collect relevant environmental, institutional, spatial, and
seasonal conditions. The empirical task is to estimate three dimensional
actor-level quantities, together with the system-level ecological quantities
defined in Section~\ref{sec:nondimensionalization}:

\begin{description}
    \item[Outside opportunity, \(w_i\).]
    The revenue-equivalent return to the best alternative that is actually
    feasible for actor \(i\), per unit of effort. It is broader than an
    observed wage: employment access, farming, tourism, migration, home
    production, social protection, risk, debt, mobility, and switching costs
    may all change the effective outside option. Here, \emph{outside
    opportunity} is shorthand for the net feasible outside option and
    therefore includes outside constraints. Gender-based norms and
    discrimination, unpaid care and household obligations, restrictions on
    mobility, and similar constraints may reduce \(w_i\) even when an
    alternative livelihood nominally exists. Gender, health, care
    responsibilities, education, and networks can therefore enter through
    both attainable returns and access to those returns.

    \item[Harvesting efficiency, \(q_i\).]
    Expected extraction per unit effort and resource stock, conditional on
    gear, skill, experience, capital, information, location, tenure, and
    health. It can be estimated from catch-per-unit-effort data while
    controlling for stock, season, habitat, and other observability effects.

    \item[Maximum feasible effort, \(\bar e_i\).]
    The largest amount of time or effective effort that actor \(i\) can devote
    to harvesting over the model period. Time-use surveys, observed peak
    effort, and stated constraints can inform this quantity. Health and
    parental or other care obligations often enter especially directly here.
\end{description}

\Needspace{9\baselineskip}
Price \(p\), carrying capacity \(K\), and regeneration rate \(r\) are
estimated for the resource system and time period. If behavioral adjustment is
of interest, panel data or repeated observations can also be used to estimate
the dimensional response coefficient \(a_i\). The nondimensional actor
quantities then follow from the same identities used in the model derivation:

\begin{equation}
    \theta_i = \frac{w_i}{p q_i K},
    \qquad
    \bar u_i = \frac{q_i\bar e_i}{r},
    \qquad
    \alpha_i = \frac{a_i pKq_i^2}{r^2}.
    \label{eq:empirical_mapping_sm}
\end{equation}

The ratios show how the dimensional quantities affect the model. A constraint that lowers
\(w_i\) tends to lower \(\theta_i\), keeping an actor in resource use at lower
resource density. A constraint that reduces available time lowers
\(\bar u_i\). A change in \(q_i\) acts in both directions: greater efficiency
lowers \(\theta_i\) and raises \(\bar u_i\). Consequently, the effect
of a social attribute depends on which dimensional quantities it changes and
how those quantities covary within actors.

\subsection{Two practical estimation routes}

\paragraph{Component-based estimation.}
When incomes, effort, catch, gear, and ecological monitoring are available,
the dimensional quantities can be estimated first and transformed using
\cref{eq:empirical_mapping_sm}. A flexible empirical specification is

\begin{equation}
    w_i=g_w(Z_i,C_i)+\varepsilon_i^w,
    \qquad
    q_i=g_q(Z_i,C_i)+\varepsilon_i^q,
    \qquad
    \bar e_i=g_e(Z_i,C_i)+\varepsilon_i^e,
    \label{eq:empirical_dependency_sm}
\end{equation}

where the functions \(g_w\), \(g_q\), and \(g_e\) may be fitted with
generalized regressions, hierarchical models, structural equations, Bayesian
networks, or another design appropriate to the data. Causal language is
warranted only when the sampling design and identifying assumptions support
it. For prediction, the immediate requirement is a defensible joint model of
the dimensional quantities, including group and contextual variation.

\paragraph{Direct threshold estimation.}
When precise income or efficiency measurements are unavailable, repeated
observations or stated-choice scenarios can estimate the resource condition at
which each actor ceases harvesting. Participation observations across resource
conditions can identify the sign change in \(y-\theta_i\), provided delayed
adjustment is distinguished from a different exit threshold. Partial pooling
can be used when each actor is observed only a few times. Gear and
catch-per-unit-effort data, combined with estimates of maximum feasible
effort, can then estimate \(\bar u_i\). This
route is particularly useful when an outside option is nonmonetary or when
switching costs make observed wages a poor measure of \(w_i\).

The two routes can be checked against each other. Direct exit responses can
be compared with thresholds implied by income and efficiency data, while
observed catch and effort can test predicted pressure. The fitted population should reproduce
both the observed active share over resource conditions and aggregate pressure
within measurement uncertainty.

\subsection{Preserving inequality and dependence}

Preserve actor identities throughout the transformation. Joint observations
or predictions of \((w_i,q_i,\bar e_i)\) determine each actor's
\((\theta_i,\bar u_i)\). Independently resampling the resulting distributions
would discard their dependence and the link to social position. Bootstrap or
posterior uncertainty should likewise propagate whole actor records through
\cref{eq:empirical_mapping_sm}.

\begin{figure}[p]
    \centering
    \includegraphics[width=0.96\textwidth,height=0.68\textheight,keepaspectratio]{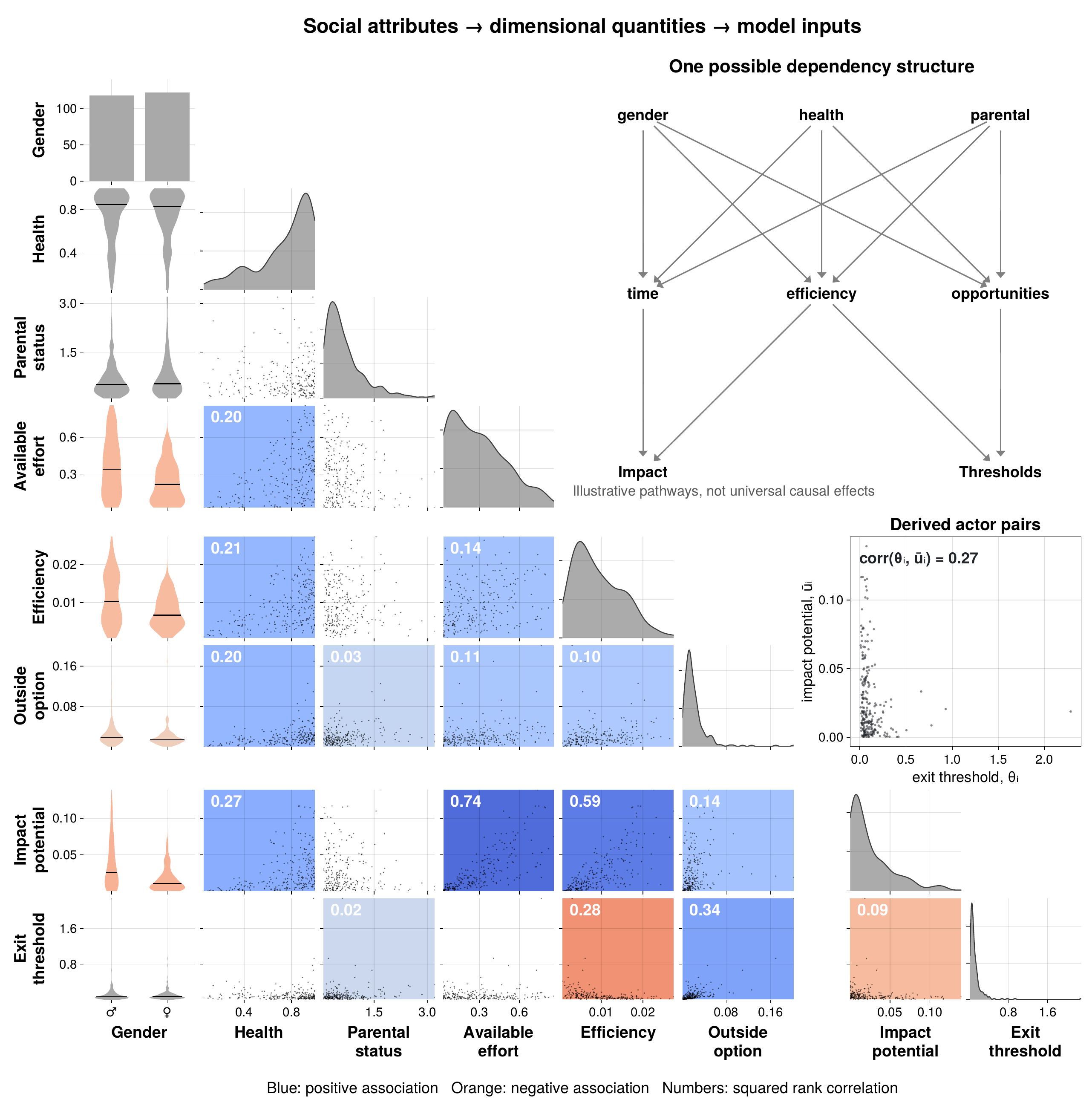}
    \caption{\textbf{Illustrative mapping from social heterogeneity to model
    quantities.} The lower-triangular matrix shows example marginal
    distributions and pairwise associations for actor attributes, the
    dimensional intermediary quantities available effort \(\bar e_i\),
    harvesting efficiency \(q_i\), and outside opportunity \(w_i\), and the
    derived relational quantities impact potential \(\bar u_i\) and exit
    threshold \(\theta_i\). The directed graph shows one possible dependency
    structure through which gender, health, and parental responsibilities
    affect time, technology, and livelihood access. The lower-right panel
    retains the resulting joint positions in
    \((\theta_i,\bar u_i)\)-space. All values and arrows are illustrative, not
    empirical estimates or universal causal assumptions; an application would
    replace them with case-specific measurements and an identified dependency
    model. Actor identities are preserved through the transformation, retaining
    the association between social attributes, exit thresholds, and impact
    potentials. For pairs of continuous variables, blue and orange backgrounds
    indicate positive and negative statistically significant Spearman
    associations, respectively; numbers are squared rank correlations.
    Gender panels compare conditional distributions, with color based on a
    two-group test.}
    \label{fig:empirical_mapping_sm}
\end{figure}

\FloatBarrier
\subsection{An illustrative extension for occupational identity}
\label{sec:identity_extension}

Social mechanisms need not be confined to changes in observed earnings.
An occupational identity can make losing a meaningful level of activity
costly even when another activity offers a higher monetary return. Representing
identity in a value function has a well-established precedent.\footnote{G. A.
Akerlof and R. E. Kranton, ``Economics and Identity,'' \textit{The Quarterly
Journal of Economics} \textbf{115}, 715--753 (2000),
\url{https://doi.org/10.1162/003355300554881}. The specific loss function here
is an illustration, not an estimated identity model or a replication of their
specification.}
The following example changes the baseline value function and is not used in
the main-text simulations.

Write \(f_i=u_i/\bar u_i\) for the fraction of available effort spent
harvesting. Suppose that an actor incurs a revenue-equivalent identity loss
below a personally meaningful activity fraction \(f_i^0\in(0,1)\):
\begin{equation}
    \ell_i(f_i)=\kappa_i\bigl[\max(0,f_i^0-f_i)\bigr]^2,
    \qquad \kappa_i>0.
    \label{eq:identity_loss_sm}
\end{equation}
In the nondimensional value units of the baseline, let
\begin{equation}
    v_i^{\mathrm{id}}(u_i,y)
    =yu_i+(\bar u_i-u_i)\theta_i-\ell_i(u_i/\bar u_i).
    \label{eq:identity_value_sm}
\end{equation}
The marginal incentive to increase resource use is then
\begin{equation}
    \frac{\partial v_i^{\mathrm{id}}}{\partial u_i}
    =y-\theta_i+
    \frac{2\kappa_i}{\bar u_i}
    \max\!\left(0,f_i^0-\frac{u_i}{\bar u_i}\right).
    \label{eq:identity_marginal_sm}
\end{equation}
The added term encourages continued harvesting when activity falls below
\(f_i^0\). Define \(\beta_i=2\kappa_i/\bar u_i\), the maximum marginal
identity incentive per unit shortfall in the effort fraction. For a fixed
resource density below the monetary threshold, the optimal activity is
\begin{equation}
    f_i^{\mathrm{id}}(y)=
    \max\!\left(0,f_i^0+\frac{y-\theta_i}{\beta_i}\right),
    \qquad y<\theta_i.
    \label{eq:identity_response_sm}
\end{equation}
For \(y>\theta_i\), the optimum is full use, \(f_i=1\); at
\(y=\theta_i\), every \(f_i\in[f_i^0,1]\) is optimal. Thus partial
harvesting remains worthwhile for
\(\theta_i-\beta_i f_i^0<y<\theta_i\), even though the monetary marginal
return favors the outside activity. These conclusions follow from the
concavity of \cref{eq:identity_value_sm} in \(u_i\), including the effort
bounds.

A constant nonmonetary marginal
benefit can be absorbed into a shifted, fixed exit threshold, preserving the
baseline geometry. The nonlinear loss above instead creates an
activity-dependent effective threshold and permits several partially active
actors. The baseline count of actors willing to harvest is then not a
sufficient description of realized pressure. Ecological balance still requires
\(\sum_i\bar u_i f_i^{\mathrm{id}}(y^*)=1-y^*\), allowing the optimal
interval at an exact threshold, but the participation construction must be
adapted. The baseline stability proof is not asserted for this extension
without an additional argument.

Identity alters behavioral valuation, not the definition of monetary income
or its Gini. Earnings and resource rent retain their baseline accounting
definitions at a given state; a welfare analysis would report identity
valuation separately.

\begin{figure}[p]
    \centering
    \includegraphics[width=\textwidth,height=0.68\textheight,keepaspectratio]{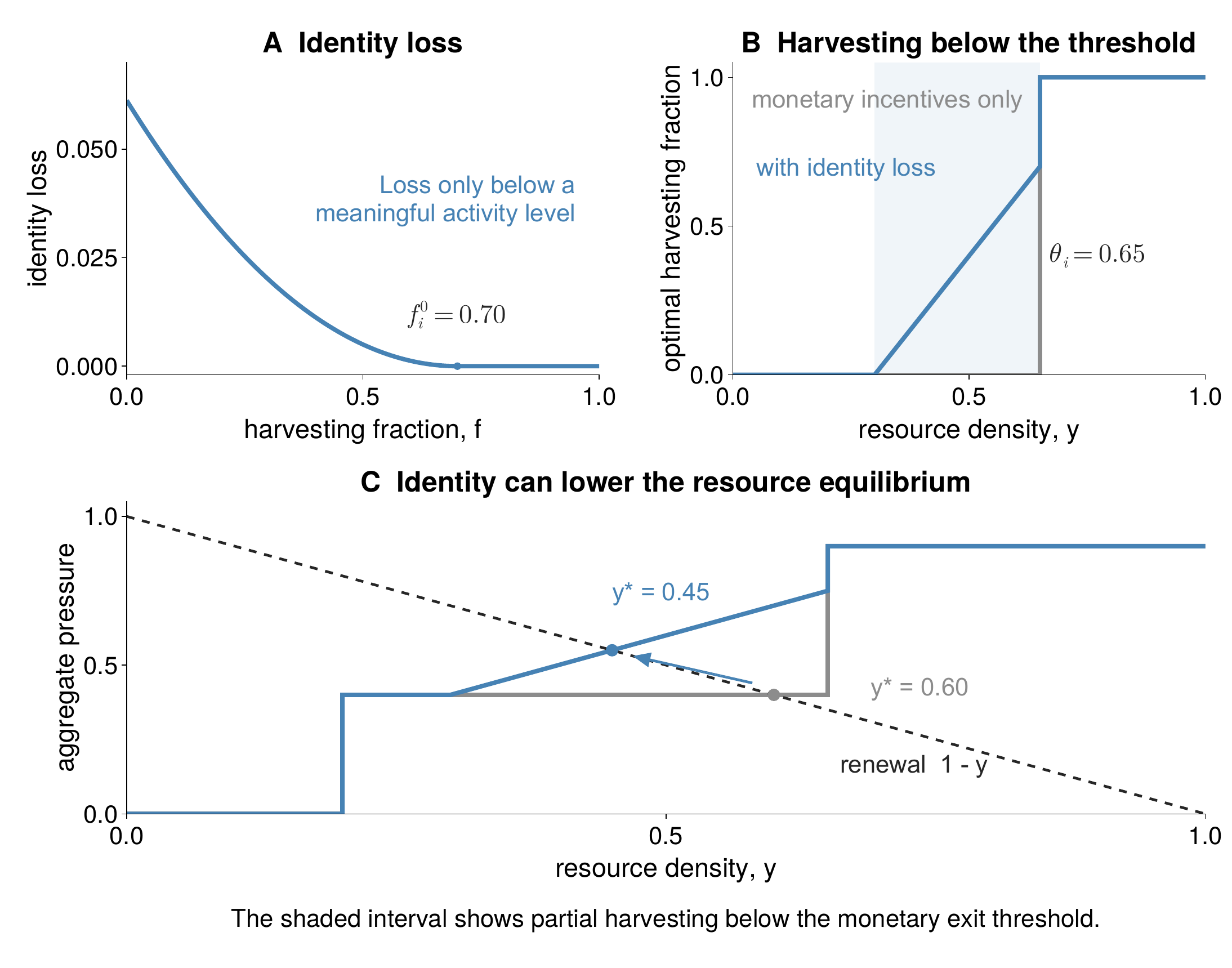}
    \caption{\textbf{Occupational identity as an extension of the baseline
    value function.} (A) Identity loss occurs only below a meaningful harvesting fraction.
    (B) The resulting incentive sustains some harvesting below the monetary
    exit threshold; a constant threshold shift would not produce this graded
    response. The shaded interval is where identity sustains partial
    harvesting below the monetary threshold. (C) In a two-actor illustration, additional low-resource
    harvesting moves the equilibrium from \(y^*=0.60\) to \(y^*=0.45\).
    The plotted response is quasi-static optimal pressure, not a time
    trajectory or the baseline required-participation curve \(I(y)\).
    The arrow compares the two equilibria rather than showing a time path.
    Vertical segments represent indifference at an exact monetary threshold.
    The monetary thresholds and impact potentials are unchanged. Parameters
    and numerical checks are recorded in Section~\ref{sec:reproducibility}.}
    \label{fig:identity_extension_sm}
\end{figure}
\clearpage
\section{Participation and extraction--resource balance}
\label{sec:curves}

Both curves measure participation as a share of all actors, in full-user
equivalents. A fully active actor contributes one equivalent, an inactive
actor zero, and a partially active actor a fraction. The participation curve
counts actors willing to harvest at a given resource density. The
required-participation curve asks how many actors, taken in exit-threshold
order, would supply enough pressure to balance renewal. This is an equilibrium
construction: during adjustment, actual use can lag behind willingness to
harvest, as shown in Section~\ref{sec:transient_dynamics}.

\subsection{Participation, including a marginal actor}

Away from an observed exit threshold, the share willing to harvest is
\begin{equation}
    P_-(y)
    =
    \frac{1}{N}
    \sum_{i=1}^{N}
    \ind(\theta_i<y).
    \label{eq:participation_lower_sm}
\end{equation}
The strict inequality is important. If some actors have \(\theta_i>1\), then
\(P_-(1)<1\): even at carrying capacity those actors prefer the outside option.
Neither thresholds nor participation are renormalized to the plotted interval.

At \(y=\theta_m\), actor \(m\) is indifferent and can supply any fraction of
their impact potential. Participation in full-user equivalents is then
\begin{equation}
    P(y)
    =
    \frac{1}{N}
    \left[
        \sum_{i=1}^{N}\ind(\theta_i<y)
        +
        \sum_{m:\theta_m=y}\frac{u_m}{\bar u_m}
    \right].
    \label{eq:participation_curve}
\end{equation}
For distinct thresholds this creates a vertical segment at each
\(\theta_m\), from
\begin{equation}
    P_-(y)
    =
    \frac{1}{N}\sum_i\ind(\theta_i<y)
    \quad\text{to}\quad
    P_+(y)
    =
    \frac{1}{N}\sum_i\ind(\theta_i\leq y).
    \label{eq:participation_bounds_sm}
\end{equation}
Thus \(P_-(y)\) counts actors strictly below the threshold, while the vertical
segment allows actors at the threshold to contribute partially. The numerical
function returns \(P_-(y)\); figures include the vertical segments.
Section~\ref{sec:marginal_actor} explains how resource balance selects a point along
a segment.

\subsection{Impact potential in exit-threshold order}

Relabel actors so that
\begin{equation}
    \theta_{(1)}
    \leq
    \theta_{(2)}
    \leq
    \cdots
    \leq
    \theta_{(N)},
    \label{eq:threshold_order_sm}
\end{equation}
and carry each actor's impact potential along with that ordering:
\(\bar u_{(1)},\ldots,\bar u_{(N)}\). The cumulative ordered impact of the
first \(n\) actors is
\begin{equation}
    C_n=\sum_{j=1}^{n}\bar u_{(j)}.
    \label{eq:cumulative_ordered_impact}
\end{equation}
The ordering is by exit threshold, not by impact size. Each contribution to
\(C_n\) is pressure, rather than a probability. Reassigning the same impact
potentials among actors can therefore change \(C_n\) without changing the
separate distributions of thresholds or impacts.

For formulas that refer to a singular marginal actor, we assume distinct exit
thresholds. If thresholds are tied, actors are accumulated as a tied group;
resource balance can select multiple actor-level allocations within that group
while leaving aggregate use and resource density unchanged.

\subsection{Required participation}

For positive resource density, \cref{eq:full_resource_nondim_sm} is stationary
when total realized pressure equals replacement:
\begin{equation}
    \sum_i u_i=1-y.
    \label{eq:required_impact}
\end{equation}
For \(y<1\), let \(n\) be the first actor in threshold order whose inclusion
reaches the required pressure:
\begin{equation}
    \sum_{j=1}^{n-1}\bar u_{(j)}
    <
    1-y
    \leq
    \sum_{j=1}^{n}\bar u_{(j)}.
    \label{eq:marginal_index_sm}
\end{equation}
The required-participation curve is
\begin{equation}
    I(y)
    =
    \frac{1}{N}
    \left[
        (n-1)
        +
        \frac{
            1-y-\sum_{j=1}^{n-1}\bar u_{(j)}
        }{
            \bar u_{(n)}
        }
    \right],
    \qquad
    I(1)=0.
    \label{eq:required_participation_sm}
\end{equation}
The first term counts fully active actors. The second expresses the residual
pressure as a fraction of the marginal actor's impact potential. Away from an
exit threshold this fractional actor is a pressure-equivalent unit, not a
prediction of partial activity. It represents an actual partially active actor
only when the curves meet at that actor's threshold.

Actors with \(\theta_i>1\) are never eligible on \(y\in[0,1]\). The numerical
curve therefore accumulates only actors who could participate. Define
\begin{equation}
    \mathcal{F}
    =
    \left\{y\in[0,1]:
    1-y\leq\sum_{i:\theta_i\leq1}\bar u_i\right\}.
    \label{eq:required_participation_feasible_set_sm}
\end{equation}
The curve \(I(y)\) is defined only on \(\mathcal{F}\). Outside this set, even
all eligible actors at full use cannot supply the required pressure. The
figure therefore leaves a gap rather than extending the curve as a flat
plateau.

\subsection{Attractor condition}

Using the vertical-segment definition in
\cref{eq:participation_curve}, the manuscript writes the attractor as
\begin{equation}
    P(y^*)=I(y^*).
    \label{eq:curve_intersection}
\end{equation}
Equivalently,
\begin{equation}
    I(y^*)\in[P_-(y^*),P_+(y^*)].
    \label{eq:curve_intersection_interval}
\end{equation}
If no actor is exactly marginal, the interval collapses to a point. If actor
\(m\) satisfies \(\theta_m=y^*\), resource balance selects their interior
activity:
\begin{equation}
    \sum_{i:\theta_i<y^*}\bar u_i+u_m^*=1-y^*,
    \qquad
    0\leq u_m^*\leq\bar u_m.
    \label{eq:impact_balance_with_marginal}
\end{equation}

\subsection{Existence, uniqueness, and stability of the positive attractor}
\label{sec:attractor_stability}

The equilibrium is a restoring balance. If actors have adjusted their use to a
resource density below the crossing, their pressure is less than renewal and
the resource recovers. Above the crossing, their pressure exceeds renewal and
the resource declines. Finite response rates can delay this adjustment; the
proof below allows for that delay.

The bounds in \cref{eq:effort_nondim_sm} are interpreted as projected dynamics,
\begin{equation}
    \frac{\dd u_i}{\dd\tau}
    =
    \Pi_{T_{[0,\bar u_i]}(u_i)}
    \!\left[\alpha_i(y-\theta_i)\right],
    \label{eq:projected_actor_dynamics_sm}
\end{equation}
where \(T_{[0,\bar u_i]}(u_i)\) is the tangent cone to the feasible interval.
Thus the unconstrained derivative is used in the interior, its negative part
is removed at \(u_i=0\), and its positive part is removed at
\(u_i=\bar u_i\). This is the continuous-time interpretation of the state
projection used in the numerical model.

\paragraph{Positive equilibrium.}
Define the pressure supplied by actors strictly below, or at or below, a
candidate resource density:
\begin{equation}
    C_-(y)=\sum_{i:\theta_i<y}\bar u_i,
    \qquad
    C_+(y)=\sum_{i:\theta_i\leq y}\bar u_i.
    \label{eq:pressure_bounds_sm}
\end{equation}
A positive equilibrium exists at \(y^*>0\) precisely when
\begin{equation}
    C_-(y^*)\leq 1-y^*\leq C_+(y^*).
    \label{eq:positive_equilibrium_condition_sm}
\end{equation}
This is the pressure-unit form of
\cref{eq:curve_intersection_interval}. The equilibrium use vector satisfies
\begin{equation}
    u_i^*=\bar u_i \quad\text{if }\theta_i<y^*,
    \qquad
    u_i^*=0 \quad\text{if }\theta_i>y^*,
    \qquad
    \sum_i u_i^*=1-y^*,
    \label{eq:equilibrium_complementarity_sm}
\end{equation}
while actors with \(\theta_i=y^*\) may be partially active. Because
\(C_-(y)\) and \(C_+(y)\) are nondecreasing whereas \(1-y\) is strictly
decreasing, the equilibrium resource density is unique. Equivalently,
\(P(y)\) is nondecreasing and \(I(y)\) is nonincreasing, so their generalized
crossing can occur at only one resource density wherever the required pressure
is attainable. Points outside \(\mathcal{F}\) are infeasible and cannot be
equilibrium crossings. Several
actors tied at \(\theta_i=y^*\) can nevertheless generate multiple actor-level
allocations with the same total use and the same \(y^*\).

\paragraph{Stability proposition.}
Assume \(\alpha_i>0\), \(\bar u_i>0\), and that the positive crossing in
\cref{eq:positive_equilibrium_condition_sm} exists. Every feasible solution
with \(y(0)>0\) approaches the equilibrium set defined by
\cref{eq:equilibrium_complementarity_sm}. In particular,
\(y(\tau)\to y^*\). If at most one actor has \(\theta_i=y^*\), the equilibrium
use vector is also unique and the resulting equilibrium point is globally
asymptotically stable relative to the positive-resource state space.

\paragraph{Proof.}
Fix any equilibrium \((\bm u^*,y^*)\) in that set and consider
\begin{equation}
    \mathcal{L}(\bm u,y)
    =
    y-y^*-y^*\log\!\left(\frac{y}{y^*}\right)
    +
    \frac{1}{2}\sum_{i=1}^{N}
    \frac{(u_i-u_i^*)^2}{\alpha_i}.
    \label{eq:attractor_lyapunov_sm}
\end{equation}
For \(y>0\), this function is nonnegative and vanishes only at the selected
equilibrium. Projection onto a convex interval gives the inequality
\begin{equation}
    \frac{u_i-u_i^*}{\alpha_i}\frac{\dd u_i}{\dd\tau}
    \leq
    (u_i-u_i^*)(y-\theta_i).
    \label{eq:projection_inequality_sm}
\end{equation}
Using resource balance at the equilibrium,
\(1-y^*-\sum_i u_i^*=0\), the derivative of
\cref{eq:attractor_lyapunov_sm} therefore satisfies
\begin{align}
    \dot{\mathcal{L}}
    &\leq
    (y-y^*)\left(1-y-\sum_i u_i\right)
    +
    \sum_i (u_i-u_i^*)(y-\theta_i)
    \nonumber\\
    &=
    -(y-y^*)^2
    +
    \sum_i (u_i-u_i^*)(y^*-\theta_i)
    \nonumber\\
    &\leq
    -(y-y^*)^2
    \leq 0.
    \label{eq:lyapunov_derivative_sm}
\end{align}
The final inequality follows directly from
\cref{eq:equilibrium_complementarity_sm}. If \(\theta_i<y^*\), then
\(u_i^*=\bar u_i\), so \(u_i-u_i^*\leq0\) while
\(y^*-\theta_i>0\). If \(\theta_i>y^*\), then \(u_i^*=0\), so
\(u_i-u_i^*\geq0\) while \(y^*-\theta_i<0\). If
\(\theta_i=y^*\), the term is zero.

The first term in \cref{eq:attractor_lyapunov_sm} diverges as
\(y\downarrow0\), so a trajectory starting with positive resource density
cannot approach the extinction boundary while \(\mathcal{L}\) is
nonincreasing. The largest invariant subset of
\(\dot{\mathcal{L}}=0\) has \(y=y^*\), all strict-threshold actors at the
bounds in \cref{eq:equilibrium_complementarity_sm}, and
\(\sum_i u_i=1-y^*\). It is exactly the equilibrium set. LaSalle's invariance
principle therefore gives convergence to that set. When the marginal
allocation is unique, the set contains one point, which proves global
asymptotic stability. \(\square\)

\paragraph{Local convergence and oscillation.}
If actor \(m\) is the unique marginal actor and is strictly inside the use
bounds, the interior variables near equilibrium are their use and the resource
density. Their linearization is
\begin{equation}
    \begin{pmatrix}
        \delta\dot u_m\\[0.15em]
        \delta\dot y
    \end{pmatrix}
    =
    \begin{pmatrix}
        0 & \alpha_m\\
        -y^* & -y^*
    \end{pmatrix}
    \begin{pmatrix}
        \delta u_m\\[0.15em]
        \delta y
    \end{pmatrix}.
    \label{eq:marginal_actor_jacobian_sm}
\end{equation}
Its characteristic polynomial is
\begin{equation}
    \lambda^2+y^*\lambda+\alpha_m y^*=0,
    \label{eq:marginal_actor_eigenvalues_sm}
\end{equation}
whose roots have negative real parts because \(y^*>0\) and
\(\alpha_m>0\). The roots may be complex, which explains damped oscillation
and overshoot without undermining stability. If no actor is marginal, all
actors remain locally pinned to their appropriate bounds and the remaining
resource perturbation decays at rate \(y^*\).

\Needspace{6\baselineskip}
\paragraph{Scope of the result.}
This proposition also applies after a policy replaces \(\theta_i\) and
\(\bar u_i\) by fixed policy-adjusted values while preserving the same
projected dynamical form. It does not by itself prove stability for policies
with additional dynamic states, such as the tradable-rights price, or with
resource-dependent bounds, such as the protected-area reduction. Those cases
require their own stability analysis or numerical convergence diagnostics.

\subsection{Distribution-independent comparative results}
\label{sec:ordering_results}

The attractor condition also yields comparative results without assuming
lognormality, random sampling, or a large population. Consider finite
populations with fixed nonnegative thresholds, positive impact potentials,
and positive response rates. Each comparison below assumes that both
populations have a positive equilibrium. Resource density is unique by the
preceding argument; equality between outcomes is allowed because a change
need not affect actors near the crossing.

\paragraph{A pressure-ordering lemma.}
If populations A and B satisfy
\(C_+^{\mathrm{A}}(y)\geq C_+^{\mathrm{B}}(y)\) for every
\(y\in[0,1]\), then \(y_{\mathrm{A}}^*\leq y_{\mathrm{B}}^*\).
The same ordering holds for the left limits \(C_-\).

\paragraph{Proof.}
Suppose instead that \(y_{\mathrm{A}}^*>y_{\mathrm{B}}^*\).
Monotonicity of the cumulative pressure implies
\[
 C_-^{\mathrm{A}}(y_{\mathrm{A}}^*)
 \geq C_+^{\mathrm{A}}(y_{\mathrm{B}}^*)
 \geq C_+^{\mathrm{B}}(y_{\mathrm{B}}^*)
 \geq 1-y_{\mathrm{B}}^*
 >1-y_{\mathrm{A}}^*.
\]
This contradicts \cref{eq:positive_equilibrium_condition_sm} for A.
The result includes marginal actors and tied thresholds. \(\square\)

\paragraph{Proposition 1: higher exit thresholds.}
Keep each actor's impact potential fixed and increase thresholds actor by
actor: \(\theta_i^{\mathrm{B}}\geq\theta_i^{\mathrm{A}}\) for every
\(i\). Then \(y_{\mathrm{B}}^*\geq y_{\mathrm{A}}^*\).

\paragraph{Proof.}
For every resource density, the actors with
\(\theta_i^{\mathrm{B}}\leq y\) form a subset of those with
\(\theta_i^{\mathrm{A}}\leq y\). Their unchanged positive potentials give
\(C_+^{\mathrm{B}}(y)\leq C_+^{\mathrm{A}}(y)\), and the lemma applies.
Nonnegative additive shifts and multiplicative increases of nonnegative
thresholds are special cases. \(\square\)

This is a statement about shifts for the same actors, not an ordering of the
unweighted threshold marginal alone. A change that also reallocates high
impact potentials can offset the threshold effect.

\paragraph{Proposition 2: higher impact potentials.}
Keep thresholds fixed and increase potentials actor by actor:
\(\bar u_i^{\mathrm{B}}\geq\bar u_i^{\mathrm{A}}\).
Then \(y_{\mathrm{B}}^*\leq y_{\mathrm{A}}^*\).

\paragraph{Proof.}
For every \(y\), the set counted in \(C_+(y)\) is unchanged and every
summand is weakly larger in B. The lemma again applies. \(\square\)

An increase in catchability usually changes both quantities. Holding outside
opportunities and effort endowments fixed, increasing \(q_i\) lowers
\(\theta_i\) and raises \(\bar u_i\). Both changes weakly lower equilibrium
resource density. Financing costs, changes in outside opportunities, or other
feedbacks require additional assumptions.

\Needspace{8\baselineskip}
\paragraph{Proposition 3: impact earlier in threshold order.}
Keep the ordered threshold sequence fixed. If every cumulative prefix of
ordered impacts is at least as large in A as in B,
\begin{equation}
    \sum_{j=1}^k\bar u_{(j)}^{\mathrm{A}}
    \geq
    \sum_{j=1}^k\bar u_{(j)}^{\mathrm{B}},
    \qquad k=1,\ldots,N,
    \label{eq:prefix_dominance_sm}
\end{equation}
then \(y_{\mathrm{A}}^*\leq y_{\mathrm{B}}^*\). With tied thresholds it is
sufficient to compare prefixes ending at the end of each tied group.

\paragraph{Proof.}
At each resource density, \(C_+(y)\) is exactly the prefix ending at the
last threshold not exceeding \(y\). Thus
\cref{eq:prefix_dominance_sm} gives the pressure ordering in the lemma.
In particular, exchange two unequal impact potentials so that the larger one
is assigned to the lower-threshold actor. Prefixes between the two actors
increase, and all other prefixes, including the total, are unchanged. This
exchange therefore weakly lowers the attractor without changing either
marginal distribution.\nobreak\ \(\square\)

Repeated exchanges place the largest impacts among the lowest-threshold
actors and weakly minimize resource density over permutations of fixed
marginals; the reverse ordering weakly maximizes it. This is an ordering
result, not a claim that the sign or magnitude of Pearson correlation alone
orders every possible dependence structure. Nor does it order monetary income
or inequality, which must be computed for the corresponding actors.

\paragraph{An exact same-marginals example.}
Take two thresholds \((0.20,0.60)\) and the same two impact potentials
\(\{0.20,0.70\}\) in both populations:
\begin{center}
\begin{tabular}{lccc}
\toprule
Pairing & \(\bar u\) at \(\theta=0.20\) &
\(\bar u\) at \(\theta=0.60\) & \(y^*\)\\
\midrule
Larger impact at higher threshold & 0.20 & 0.70 & 0.60\\
Larger impact at lower threshold & 0.70 & 0.20 & 0.30\\
\bottomrule
\end{tabular}
\end{center}
In the first population, use \((0.20,0.20)\) balances renewal at
\(y^*=0.60\); the second actor is marginal. In the second population,
use \((0.70,0)\) balances renewal at \(y^*=0.30\), between thresholds.
The threshold mean is 0.40 and the impact-potential mean is 0.45 in both
populations, and both separate distributions are identical. The different
attractors arise only from their pairing. The simulations and marginal-actor
curve interpolation reproduce these exact balances.

These results hold without fitting a particular case, but do not imply that
every increase in threshold variance or every change in correlation has the
same effect. A spread can move cumulative
pressure in opposite directions on either side of a crossing. The dispersion
examples in Figure 3 are therefore controlled illustrations, not a theorem
that a mean- or median-preserving spread always lowers resource density.

\begin{figure}[p]
    \centering
    \includegraphics[width=\textwidth,height=0.68\textheight,keepaspectratio]{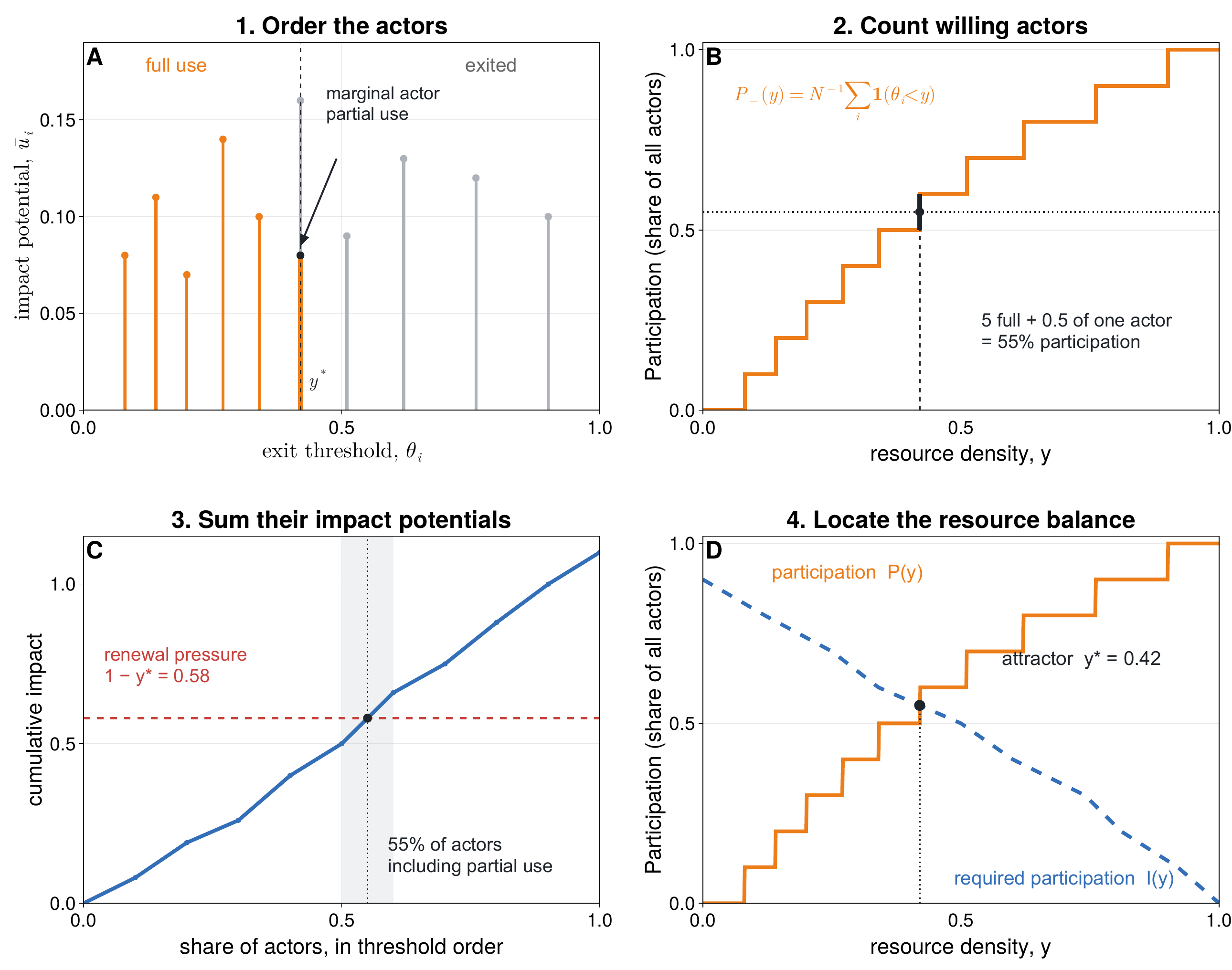}
    \caption{\textbf{Constructing the attractor from ordered actors.}
    (A) Actors are ordered by exit threshold; total stem height is impact
    potential. Orange segments show equilibrium use and gray segments unused
    potential. The black point marks partial use by the marginal actor.
    (B) Counting actors to
    the left of each resource density gives the strict participation boundary
    \(P_-(y)\); the vertical segment at an exact threshold includes partial use
    by a marginal actor. (C) Cumulative impact in the same actor order is
    compared with the balancing pressure \(1-y\). Interpolating within the
    marginal actor gives the required share of full-user equivalents.
    Straight segments represent fractional use between successive full-actor
    totals; the shaded interval is the marginal actor's contribution.
    (D) The intersection of participation and required participation gives the
    attractor. The small deterministic population is used only to make every
    step visible.}
    \label{fig:attractor_construction_sm}
\end{figure}
\clearpage
\section{Why a marginal actor creates a vertical participation segment}
\label{sec:marginal_actor}

Partial activity changes the height of the participation curve at one
threshold, not the threshold itself. The corresponding part of the curve is
therefore vertical rather than sloped.

This section first assumes distinct exit thresholds, so at most one actor is
marginal. With tied thresholds the same construction applies to the tied group:
resource balance fixes its aggregate activity, although the allocation within
the group need not be unique.

Between two adjacent exit thresholds,
\begin{equation}
    \theta_{(m)}<y<\theta_{(m+1)},
\end{equation}
the set of willing actors is unchanged. Actors with \(\theta_i<y\) have a
positive harvesting incentive and
\begin{equation}
    \frac{\dd u_i}{\dd\tau}
    =
    \alpha_i(y-\theta_i)>0
\end{equation}
until they reach \(\bar u_i\). Actors with \(\theta_i>y\) move toward zero.
Therefore \(P_-(y)\) is horizontal between thresholds.

An actor can remain at an interior activity only when
\begin{equation}
    y=\theta_m.
\end{equation}
At that resource density,
\begin{equation}
    \frac{\dd u_m}{\dd\tau}=0
\end{equation}
for every \(u_m\in[0,\bar u_m]\). The actor equation establishes
indifference but does not select the equilibrium activity. Resource balance
does:
\begin{equation}
    u_m^*
    =
    1-y^*
    -
    \sum_{i:\theta_i<y^*}\bar u_i,
    \qquad
    0\leq u_m^*\leq\bar u_m.
    \label{eq:marginal_actor_activity}
\end{equation}
The marginal actor's threshold fixes \(y^*=\theta_m\); ecological balance fixes
their realized activity. Their contribution to participation is
\(u_m^*/(N\bar u_m)\), which locates the attractor along the vertical segment
in \cref{eq:participation_bounds_sm}. An actor at half of their impact
potential, for example, contributes half a full-user equivalent, or
\(1/(2N)\) of population participation. The point lies halfway up that actor's
vertical segment.
\clearpage
\section{Behavioral response rates and transient dynamics}
\label{sec:transient_dynamics}

The attractor geometry depends on \(\theta_i\) and \(\bar u_i\), but not on
\(\alpha_i\). The response rates determine how the system approaches the
crossing. When a positive crossing exists, the stability proof in
Section~\ref{sec:attractor_stability} shows that all positive-resource trajectories
of the baseline model approach it. Response rates affect the duration,
overshoot, and possible oscillation along the way.

To isolate this role, hold the population fixed and multiply every
\(\alpha_i\) by the same scalar. Slow behavioral response relative to
ecological renewal changes use gradually. Faster response allows many actors
to increase use while the resource remains abundant, so combined pressure can
carry the resource below the attractor before declining stock reverses their
incentives. The path may overshoot, loop around the crossing, or oscillate
before settling even though the final attractor is unchanged.

\begin{figure}[p]
    \centering
    \includegraphics[width=\textwidth,height=0.68\textheight,keepaspectratio]{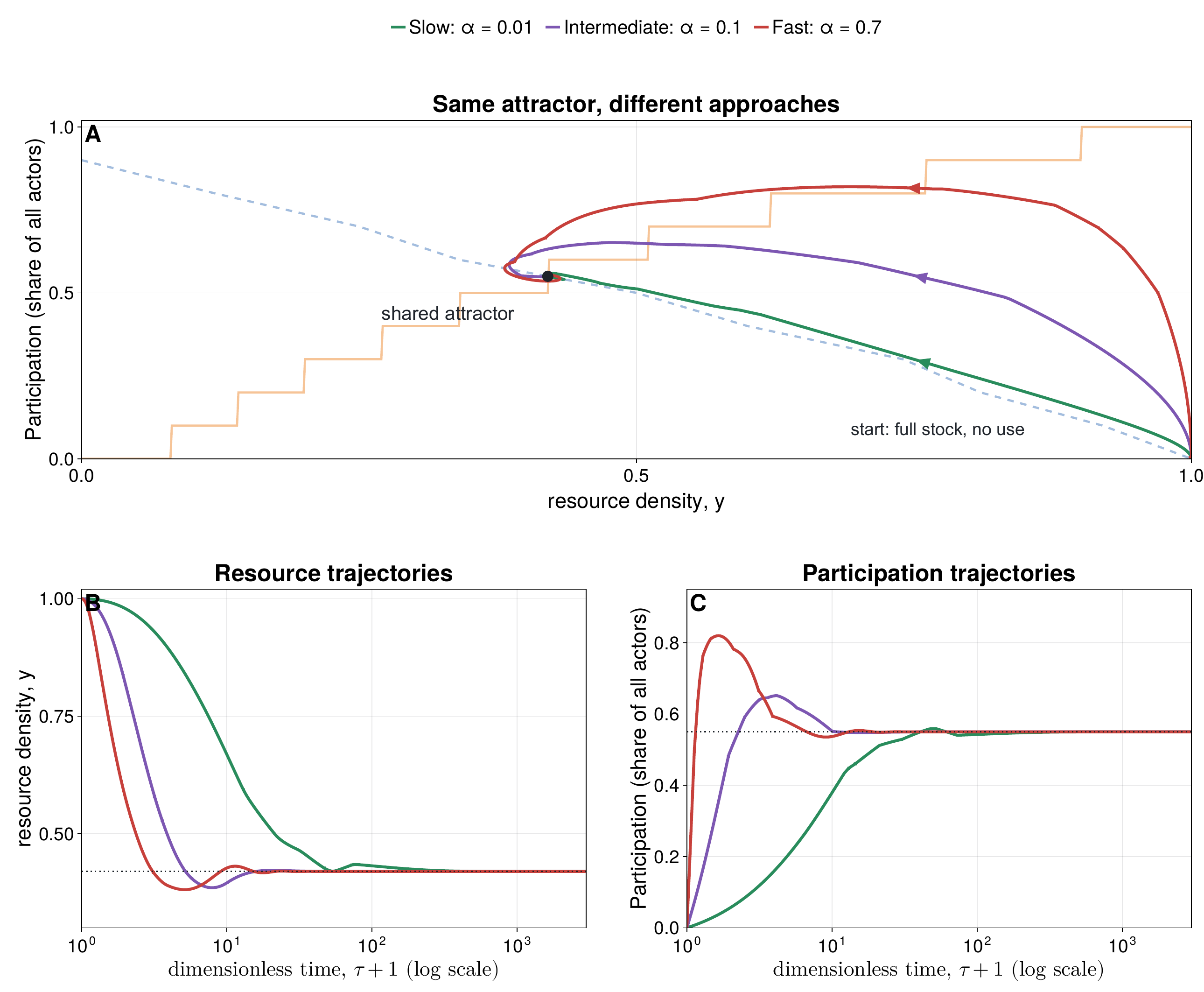}
    \caption{\textbf{Response rates change trajectories, not the attractor.}
    Exit thresholds and impact potentials are identical in all simulations;
    only the common nondimensional response rate \(\alpha\) changes.
    (A) Phase-plane trajectories begin at full resource density and zero use
    and converge to the same black attractor; arrows show the direction of
    time along the computed paths. (B) Faster response causes a
    deeper temporary resource decline. (C) Faster response creates a larger
    temporary participation overshoot. Time is shown on a logarithmic axis so
    early adjustment and long-run convergence remain visible together.}
    \label{fig:adjustment_dynamics_sm}
\end{figure}

\Cref{fig:adjustment_dynamics_sm} numerically integrates
\cref{eq:effort_nondim_sm,eq:full_resource_nondim_sm}. Identical long-run
balances can therefore involve very different temporary resource declines
and levels of participation.
\clearpage
\section{Policy instruments: mechanisms, geometry, and incidence}
\label{sec:policy_definitions}

The open-access value function is
\begin{equation}
    v_i^{\mathrm{OA}}
    =
    u_i y+(\bar u_i-u_i)\theta_i,
    \qquad
    \frac{\partial v_i^{\mathrm{OA}}}{\partial u_i}
    =
    y-\theta_i.
    \label{eq:value_open_access_sm}
\end{equation}
A policy can change four distinct objects:
\begin{enumerate}
    \item the exit threshold \(\theta_i\), which changes willingness to use the
    resource;
    \item the impact potential \(\bar u_i\), which changes pressure supplied by
    an active actor;
    \item access, which determines who may use the resource; and
    \item rents or transfers, which determine who gains from the institution.
\end{enumerate}
The first three can move the attractor. Rent allocation moves it only if it
also changes thresholds, impact potentials, or access. Each instrument has an
open-access limit: no sanction or exclusion, a nonbinding tradable quota with
zero rights price, no protected area, or no economic intervention. In each
case, the actor and resource equations reduce to open access. A zero quota
\(Q=0\) is not an absence of regulation; it permits no quota use.

\paragraph{Income accounting and resource rent.}
All policies use the same accounting definitions. Let \(B_i\) be harvest
revenue retained by actor \(i\) after any royalty,
\(C_i\) the outside earnings forgone by harvesting, and \(W_i^0\) the
income available if the actor allocates the entire effort endowment to outside
activities. Actual outside earnings are \(W_i=W_i^0-C_i\). Resource rent is
the resource surplus before use-right transfers:
\begin{equation}
    \mathcal R_i=B_i-C_i,
    \qquad
    v_i=B_i+W_i+F_i=W_i^0+\mathcal R_i+F_i,
    \label{eq:income_rent_decomposition_sm}
\end{equation}
where \(F_i\) is a net rights transfer, positive for sellers and negative
for buyers. Thus \(\mathcal R_i+F_i\) is the actor's resource-related gain
relative to the outside-only allocation. At market clearing \(\sum_iF_i=0\);
during price adjustment its residual is reported, not silently set to zero.
For open access, \(B_i=yu_i\), \(C_i=\theta_i u_i\), and
\(W_i^0=\theta_i\bar u_i\). A partially active actor has both positive
outside earnings and an opportunity cost. Income plots therefore distinguish
actual outside earnings (grey), forgone outside earnings recovered within
harvest revenue (lighter shading), and resource rent (darker shading).
Adding these segments gives actor income; opportunity cost is not an
additional earning on top of harvest revenue.

State receipts \(G_i\) are recorded separately from actor income. Gross
harvest revenue before a royalty is \(B_i+G_i\), not resource rent, and
unrecycled receipts are excluded from actors' income and their Gini. All
comparisons use the original common numeraire \(pKr\); it is not changed to
\(p(1-\rho)Kr\) when a royalty is imposed. The policy-specific formulas below
determine physical use, outside returns, and access before this decomposition
is evaluated. Resource rent can be negative away from an attractor and is not
clipped to zero.

\subsection{Use-right allocation}

Impact potential \(\bar u_i\) is a physical limit, \(R_i\) is an institutional
allocation, and \(u_i\) is actual use. The meaning of the allocation differs
between exclusive and tradable rights:

\begin{center}
\begin{tabular}{p{0.19\textwidth}p{0.34\textwidth}p{0.37\textwidth}}
\toprule
Institution & Meaning of \(R_i\) & How \(u_i\) is determined \tabularnewline
\midrule
\raggedright Exclusive use rights
&
\raggedright Actor \(i\)'s authorized-use threshold. A sanction applies whenever
\(u_i>R_i\), including when \(u_i\leq\bar u_i\).
&
\raggedright The actor responds to resource returns and the expected sanction. Under strong
enforcement, actors assigned \(R_i=0\) are excluded. Rights are not traded.
\tabularnewline
\addlinespace
\raggedright Tradable use rights
&
\raggedright Actor \(i\)'s initial endowment from an aggregate quota \(Q\), with
\(\sum_iR_i=Q\).
&
\raggedright Actors buy or sell rights at price \(\phi\). Final use can exceed or fall below
the initial endowment, so \(u_i\) need not equal \(R_i\).
\tabularnewline
\bottomrule
\end{tabular}
\end{center}

Thus \(R_i\) answers different institutional questions. For exclusive rights:
``How much may this actor use before a sanction applies?'' For tradable rights:
``How much of the collective quota did this actor receive before trade?''

\subsection{Exclusive use rights}
\label{sec:exclusive_use_rights}

\paragraph{Institutional mechanism.}
Let \(S\geq0\) be the expected per-unit sanction on unauthorized
use. The manuscript policy is
\begin{equation}
    v_i^{\mathrm{EUR}}
    =
    u_i y+(\bar u_i-u_i)\theta_i
    -
    S\max(0,u_i-R_i),
    \qquad
    0\leq R_i\leq\bar u_i.
    \label{eq:value_exclusive_sm}
\end{equation}
Only use exceeding \(R_i\) is sanctioned; authorized use is unpenalized.
An actor may have the physical potential to use more than their right allows.
The separate bound \(u_i\leq\bar u_i\) limits physical use. With
\(y\leq1\), \(\theta_i\geq0\), and \(S\geq1\), the marginal
return to a sanctioned unit cannot be positive:
\begin{equation}
    y-\theta_i-S\leq0.
    \label{eq:exclusive_strong_sanction_sm}
\end{equation}

\begin{figure}[htbp]
    \centering
    \includegraphics[width=\textwidth,height=0.68\textheight,keepaspectratio]{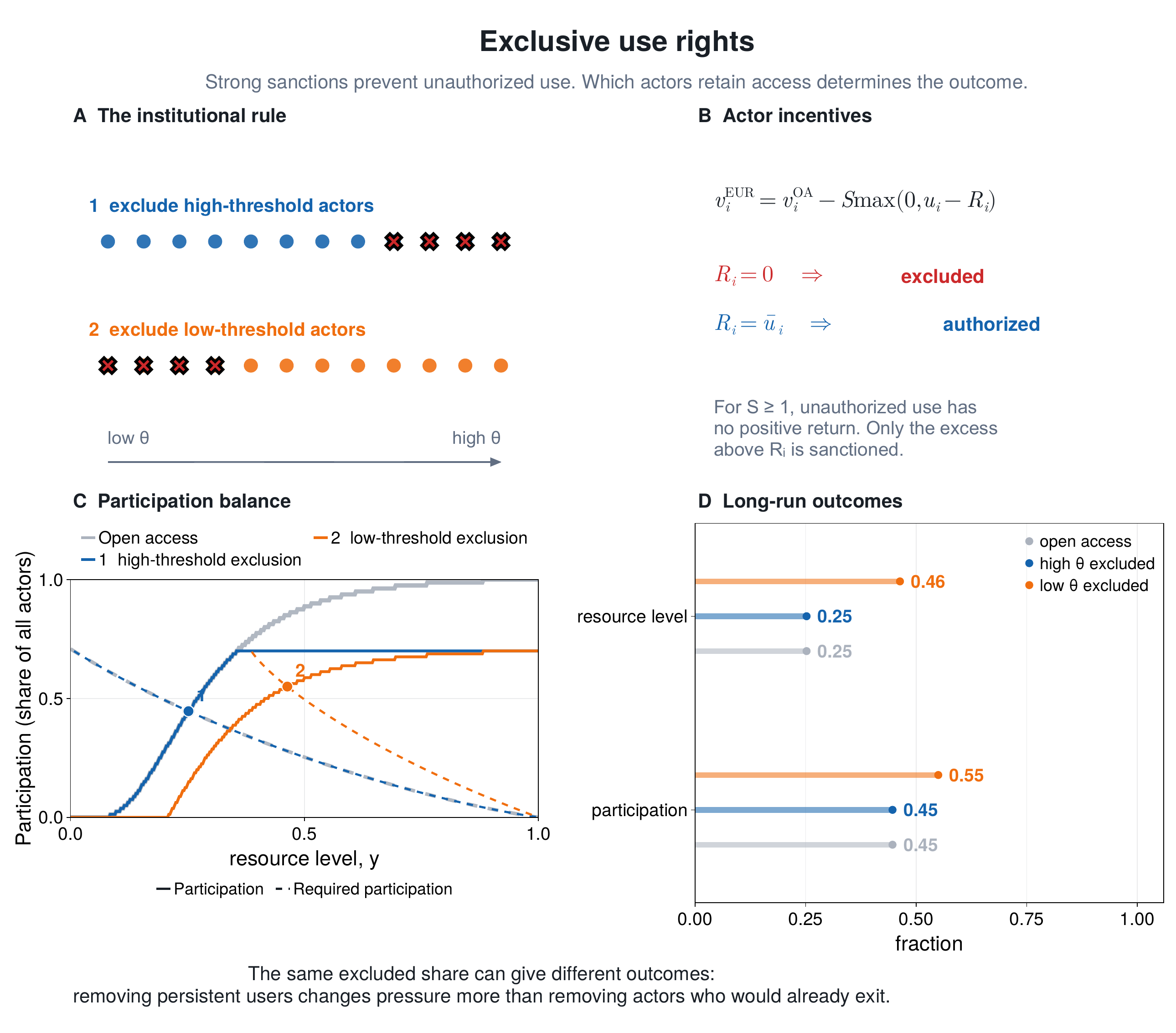}
    \caption{\textbf{Exclusive use rights: institutional rule, mathematical
    mechanism, geometry, and outcome.}
    Panels show (A) two ways to exclude the same share
    of actors, (B) the sanction term and the binary rights used in the numerical
    comparison, (C) the resulting participation curves (solid), sustainable-
    participation curves (dashed), and simulated attractors (points), and
    (D) the simulated long-run resource and participation outcomes. Both
    scenarios exclude 30\% of a deterministic ordered-quantile population.
    Unlike main Figure~4, this illustration fixes the excluded share rather
    than matching the final resource level.
    Excluding high-threshold actors has little effect because many would already
    exit at low resource density; excluding low-threshold actors removes users
    who otherwise remain active and therefore raises the resource attractor.}
    \label{fig:exclusive_policy_explainer_sm}
\end{figure}

\paragraph{Binary policy used in Figure 4.}
Let \(E(f_E)\) be the set containing a fraction \(f_E\) of actors selected for
exclusion. In the full-compliance comparison,
\begin{equation}
    R_i
    =
    \begin{cases}
        0, & i\in E(f_E),\\
        \bar u_i, & i\notin E(f_E).
    \end{cases}
    \label{eq:exclusive_binary_rights_sm}
\end{equation}
The figure compares selection from opposite ends of the exit-threshold
distribution: excluding high-\(\theta_i\) actors removes users likely to exit
early, whereas excluding low-\(\theta_i\) actors removes users likely to remain
active at low resource density. Excluding the same fraction can therefore
produce different resource outcomes. Figure~4 instead adjusts each excluded
fraction to achieve a resource density near 0.5;
\cref{fig:exclusive_policy_explainer_sm} holds the excluded share fixed to
isolate the effect of selection.

\paragraph{Numerical specialization.}
The numerical comparison uses a binary exclusion mask
\(m_i=\ind(i\in E)\) and the adjusted threshold
\begin{equation}
    \theta_i^{\mathrm{EUR}}=\theta_i+m_i.
    \label{eq:exclusive_threshold_equivalence_sm}
\end{equation}
Since \(0\leq y\leq1\), excluded actors have no positive harvesting
incentive. The mask is not a divisible use right: \(R_i\) retains its meaning
in \cref{eq:value_exclusive_sm,eq:exclusive_binary_rights_sm}.

\FloatBarrier
\subsection{Tradable use rights}
\label{sec:tradable_use_rights}

\paragraph{Quota accounting and the effort rights used in Figure 4.}
Let \(Q\) be the aggregate quota, denominated either in realized effort or in
catch. Define actor \(i\)'s use of the quota as
\begin{equation*}
    z_i(y,u_i)
    =
    \begin{cases}
        u_i, & \text{effort quota},\\
        y u_i, & \text{catch quota}.
    \end{cases}
\end{equation*}
Each initial endowment \(R_i\) is expressed in the same unit as \(Q\), and
\begin{equation}
    \sum_{i=1}^{N}R_i=Q.
\end{equation}
The common rights price is \(\phi\geq0\). Actor income is
\begin{equation}
    v_i^{\mathrm{TUR}}
    =
    u_i y+(\bar u_i-u_i)\theta_i
    +\bigl(R_i-z_i(y,u_i)\bigr)\phi.
    \label{eq:value_tradable_sm}
\end{equation}
An actor with \(z_i<R_i\) is a net seller; an actor with \(z_i>R_i\) is a net
buyer. For the effort quota used in Figure 4, \(z_i=u_i\), so the price changes
the marginal return:
\begin{equation}
    \frac{\partial v_i^{\mathrm{TUR}}}{\partial u_i}
    =
    y-\theta_i-\phi,
    \qquad
    \theta_i^{\mathrm{TUR}}=\theta_i+\phi.
    \label{eq:tradable_threshold_shift_sm}
\end{equation}
Scarcer rights therefore shift the full threshold distribution additively to
the right. The impact potentials are unchanged.

\paragraph{Initial allocation and incidence.}
Equal allocation gives
\begin{equation}
    R_i^{\mathrm{equal}}=\frac{Q}{N}.
\end{equation}
Historical allocation uses open-access activity:
\begin{equation}
    n^{\mathrm{OA}}
    =
    \sum_{j=1}^{N}\ind(u_j^{\mathrm{OA}}>0),
    \qquad
    R_i^{\mathrm{hist}}
    =
    \frac{Q}{n^{\mathrm{OA}}}
    \ind(u_i^{\mathrm{OA}}>0).
    \label{eq:historical_rights_sm}
\end{equation}
Thus all actors who used the resource under open access, including a
partially active marginal actor, receive the same initial right. Actors who
did not participate receive no initial right.
Historical activity determines eligibility, not the size of the endowment.
Under frictionless trade, the same \(Q\) produces the same market price, final
use allocation, and ecological attractor under either initial allocation.
Initial rights determine who receives scarcity rent. At an interior
market-clearing equilibrium,
\begin{equation}
    \sum_i\bigl(R_i-z_i(y,u_i)\bigr)\phi=0,
    \label{eq:tradable_transfer_balance_sm}
\end{equation}
so trade reallocates modeled actor income rather than creating it.

\paragraph{Dynamic price discovery.}
For effort rights, desired adjustment before applying physical use bounds is
\begin{equation}
    \dot u_i^{\,0}
    =
    \alpha_i(y-\theta_i-\phi).
\end{equation}
At the current allocation, unused rights and rights deficits are
\begin{align}
    S_R
    &=
    \sum_i\max\{R_i-z_i,0\},
    \\
    D_R
    &=
    \sum_i\max\{z_i-R_i,0\}.
\end{align}
Because \(\sum_iR_i=Q\), their difference is aggregate excess use. The price
is constrained to be nonnegative and follows the projected continuous-time
adjustment
\begin{equation}
    \frac{\dd\phi}{\dd\tau}
    =
    \Pi_{T_{\mathbb{R}_+}(\phi)}
    \left[\kappa(D_R-S_R)\right]
    =
    \Pi_{T_{\mathbb{R}_+}(\phi)}
    \left[\kappa\left(\sum_i z_i-Q\right)\right],
    \qquad \kappa>0.
    \label{eq:tradable_price_dynamics_sm}
\end{equation}
Here \(\Pi_{T_{\mathbb{R}_+}(\phi)}\) removes a negative price derivative at
\(\phi=0\). At equilibrium, a slack quota has zero price; a positive price
requires use to equal the quota.

Use follows the price-adjusted actor dynamics subject only to the physical
bounds \(0\leq u_i\leq\bar u_i\). During price discovery, aggregate desired
use may temporarily differ from \(Q\). This difference drives price adjustment
in \cref{eq:tradable_price_dynamics_sm}. Policy simulations begin at the
open-access attractor. If open-access use exceeds \(Q\), the positive excess
immediately raises \(\phi\), shifts all effort-right thresholds by the same
amount, and lowers the marginal incentive to harvest. At equilibrium, the
market complementarity conditions
\begin{equation}
    \phi\geq0,
    \qquad
    Q-\sum_i z_i\geq0,
    \qquad
    \phi\left(Q-\sum_i z_i\right)=0
    \label{eq:tradable_complementarity_sm}
\end{equation}
must hold. The numerical state projection enforces
\(0\leq u_i\leq\bar u_i\), \(0\leq y\leq1\), and \(\phi\geq0\) after every
explicit solver stage. The verification outputs report the signed final excess use
\(\sum_i z_i-Q\), the quota violation, complementarity residual, and
\(\dot\phi\) to check market convergence.

\paragraph{Catch-right extension.}
For a catch quota, \(Q\), \(R_i\), supply, and demand are all measured in catch
units and \(z_i=yu_i\). The transfer is \((R_i-yu_i)\phi\), so marginal return
is
\begin{equation}
    y(1-\phi)-\theta_i.
    \label{eq:yield_right_return_sm}
\end{equation}
The catch-right price wedge is therefore \(y\phi\), not the additive effort
wedge \(\phi\). Figure 4 and the paper's numerical comparison use effort
rights; catch rights are an implementation extension.

\begin{figure}[htbp]
    \centering
    \includegraphics[width=\textwidth,height=0.68\textheight,keepaspectratio]{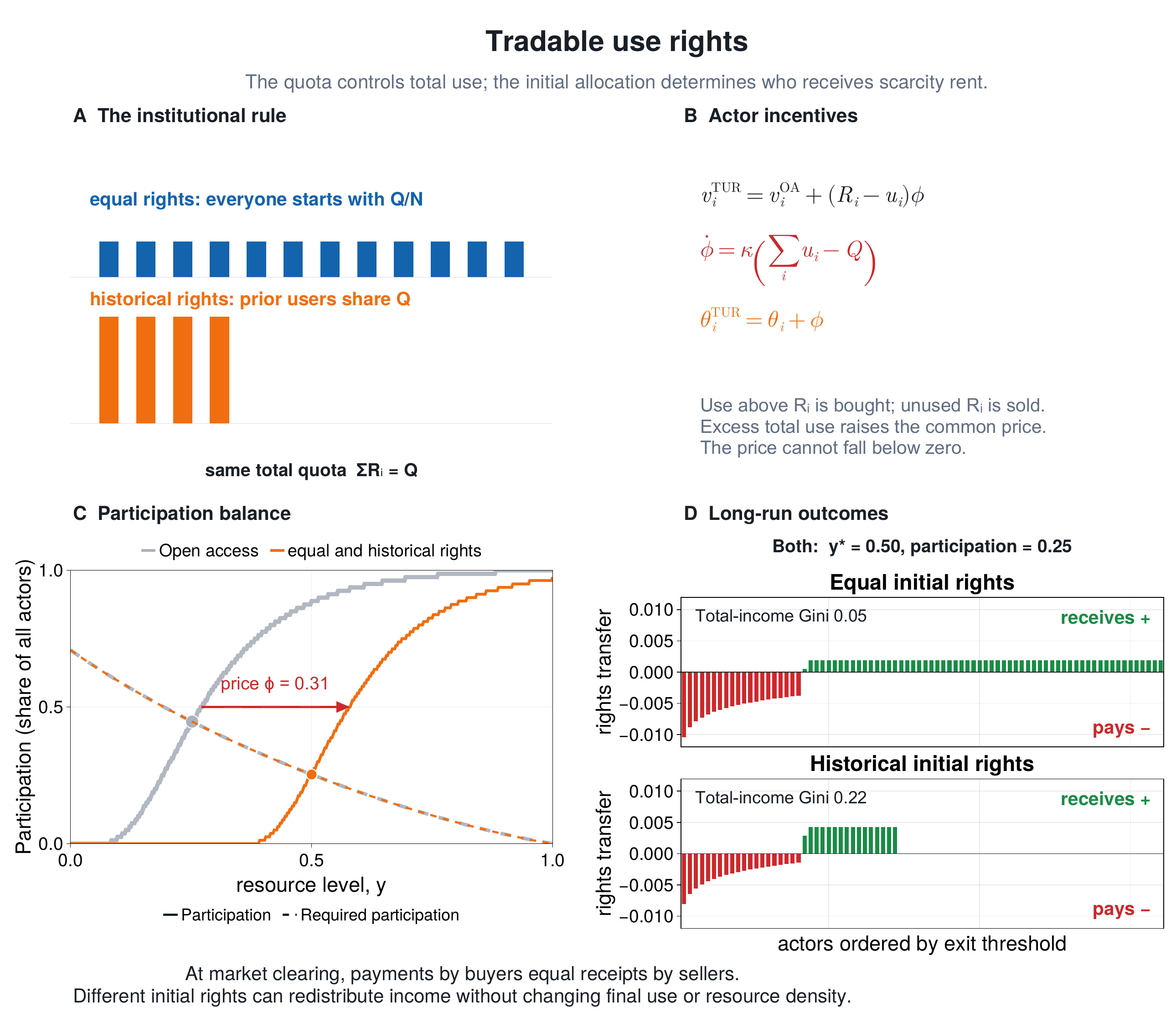}
    \caption{\textbf{Tradable use rights: quota control and rent incidence are
    distinct.}
    Panels show (A) equal and historical allocations of
    the same aggregate effort quota \(Q\), (B) the rights transfer in actor
    income, price adjustment, and additive threshold shift, (C) the
    simulated quota equilibrium, and (D) transfer income under the two initial
    allocations on a shared vertical scale. Positive bars are receipts by
    sellers and negative bars are payments by buyers; their sum is zero at
    market clearing. Gini annotations refer to total actor income, not the
    transfers alone. The price equation in B applies when \(\phi>0\), with
    negative price adjustment suppressed at zero.
    With frictionless trade, equal and historical allocations produce the same
    price, final use, participation, and ecological attractor, but they allocate
    the scarcity rent differently through \((R_i-u_i)\phi\).}
    \label{fig:tradable_policy_explainer_sm}
\end{figure}

\FloatBarrier
\subsection{Protected areas}
\label{sec:protected_areas}

A protected area combines an access effect with ecological spillover. Let
\(f_p\in[0,1)\) be the protected fraction and \(m\geq0\) the mobility rate
between protected and exploited habitat.

\paragraph{Access effect.}
Only \(1-f_p\) of the habitat remains accessible. The actor's marginal return
becomes
\begin{equation}
    (1-f_p)y-\theta_i,
\end{equation}
so the equilibrium threshold is
\begin{equation}
    \theta_i^{\mathrm{PA}}
    =
    \frac{\theta_i}{1-f_p}.
    \label{eq:protected_threshold_sm}
\end{equation}
The threshold transformation used in the reduced numerical model preserves
this equilibrium condition. It is an equilibrium reduced form; without an
offsetting rescaling of \(\alpha_i\), it does not claim to preserve the exact
dimensional speed of behavioral adjustment.

\paragraph{Spillover effect.}
The explicit two-patch dynamics are
\begin{align}
    \frac{\dd y_u}{\dd\tau}
    &=
    y_u\left(1-y_u-\sum_i u_i\right)
    +
    \frac{f_p}{1-f_p}m(y_p-y_u),
    \\
    \frac{\dd y_p}{\dd\tau}
    &=
    y_p(1-y_p)-m(y_p-y_u).
    \label{eq:protected_two_patch_sm}
\end{align}
Here \(y_u\) and \(y_p\) are resource densities in the exploited and protected
patches. The area factor makes biomass leaving one patch equal biomass
entering the other. To eliminate the protected-patch state, hold exploited
density at \(y\), set the protected-patch derivative to zero, and take the
nonnegative equilibrium branch:
\begin{equation}
    y_p(y)
    =
    \frac{(1-m)+\sqrt{(1-m)^2+4my}}{2}.
    \label{eq:protected_patch_density_sm}
\end{equation}
The spillover contribution relative to the intrinsic renewal rate is
\begin{equation}
    h(y)
    \equiv
    \frac{\tau_s(y)}{r}
    =
    \frac{f_p}{1-f_p}
    m
    \frac{y_p(y)-y}{\max(y,\varepsilon)}.
    \label{eq:protected_spillover_sm}
\end{equation}
Away from the numerical floor, setting the exploited-patch equation to zero at
positive density gives the physical-use balance
\begin{equation}
    \sum_i u_i = 1-y+h(y).
    \label{eq:protected_physical_balance_sm}
\end{equation}
To express the same equilibrium against the ordinary one-resource replacement
target \(1-y\), define
\begin{equation}
    \kappa(y)
    =
    \frac{1-y}{1-y+h(y)},
    \qquad
    \bar u_i^{\mathrm{PA}}(y)=\kappa(y)\bar u_i.
    \label{eq:protected_impact_sm}
\end{equation}
Then
\begin{equation}
    \kappa(y)\sum_i u_i
    =
    \kappa(y)\{1-y+h(y)\}
    =
    1-y,
\end{equation}
so the reduced curve and the explicit two-patch model have the same positive
equilibrium. They do not have identical transients: the two-patch model tracks
\(y_p\) as an independent state, whereas the reduction substitutes its
conditional equilibrium \(y_p(y)\). Scaling by \(1/(1+h)\) would not preserve
the equilibrium balance.

The factor \(\kappa\) expresses use in ecologically equivalent pressure units;
it does not remove physical gear or available time. The reduced simulation stores
\(u_i^{\mathrm{eq}}=\kappa(y)u_i\), while income is evaluated from physical use
\(u_i=u_i^{\mathrm{eq}}/\kappa(y)\) and the untransformed physical endowment
\(\bar u_i\). In particular,
\begin{equation}
    v_i^{\mathrm{PA}}
    =u_i(1-f_p)y+(\bar u_i-u_i)\theta_i.
    \label{eq:protected_income_sm}
\end{equation}
The implementation uses \(\varepsilon=10^{-6}\) near \(y=0\) and the
continuous limit of \(\kappa(y)\) at \(y=1\).

\paragraph{Tourism extension in Figure 4.}
The second protected-area scenario adds an outside-income effect. The
main-text notation \(\theta_i^*=1.2\theta_i\) denotes the tourism-adjusted
threshold before protected-area access scaling. The final effective threshold
used in the protected-area dynamics is therefore
\begin{align}
    \theta_i^*
    &=
    1.2\,\theta_i,
    \\
    \theta_i^{\mathrm{PA+tourism}}
    &=
    \frac{\theta_i^*}{1-f_p}
    =
    \frac{1.2\,\theta_i}{1-f_p}
    =
    1.2\,\theta_i^{\mathrm{PA}}.
    \label{eq:protected_tourism_sm}
\end{align}
Tourism therefore raises outside opportunities first; the access restriction
then divides the adjusted threshold by \(1-f_p\). Both scenarios use the same
\(f_p=0.50\), \(m=0.30\), and population of \(N=140\) deterministic
ordered-quantile actors. Protection acts uniformly rather than selecting
individual actors. Each policy run starts from the open-access equilibrium.
Physical open-access use is first mapped to the reduced state,
\(u_i^{\mathrm{eq}}=\kappa(y^{\mathrm{OA}})u_i^{\mathrm{OA}}\), before
integration. Solver settings are given in Section~\ref{sec:numerical_integration}.

\begin{figure}[htbp]
    \centering
    \includegraphics[width=\textwidth,height=0.68\textheight,keepaspectratio]{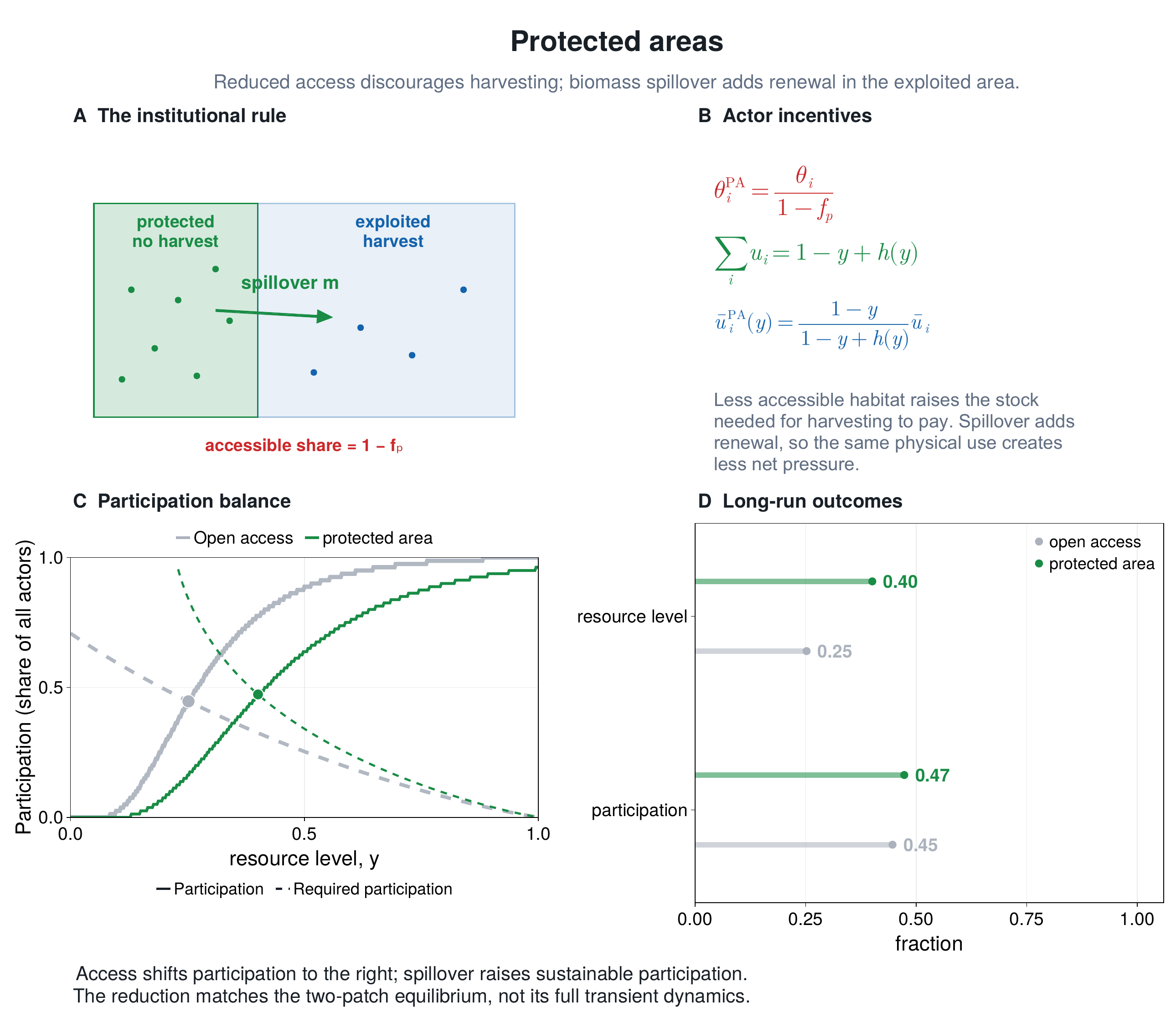}
    \caption{\textbf{Protected areas act through access and ecological
    spillover.}
    Panels show (A) harvest closure in the protected
    share and biomass spillover into the exploited share, (B) the access-induced
    threshold shift, the two-patch equilibrium balance, and the equivalent
    one-resource impact transformation, (C) the simulated participation and
    sustainable-participation curves, and (D) the resulting long-run resource
    and participation outcomes. Protection shifts the participation curve to
    the right because less habitat is accessible and bends the sustainable-
    participation curve upward because spillover reduces the net pressure of a
    given level of physical use.}
    \label{fig:protected_policy_explainer_sm}
\end{figure}

\FloatBarrier
\subsection{Incentive-based economic policies}
\label{sec:economic_instruments}

\paragraph{Additive incentive changes.}
A charge or expected sanction proportional to realized use, with a constant
marginal rate \(\delta_i\) in the original nondimensional value units, adds
\(-\delta_i u_i\) to the value function. Its marginal harvesting return is
\(y-\theta_i-\delta_i\), so the effective exit threshold shifts additively:
\begin{equation}
    \theta_i^*=\theta_i+\delta_i.
\end{equation}
Positive \(\delta_i\) makes use less attractive; negative \(\delta_i\) makes it
more attractive. A genuinely lump-sum entry fee or a payment conditional on
complete exit is not a constant marginal charge. Such an instrument requires
an explicit participation-choice rule and does not automatically reduce to
this additive transformation of the bounded adjustment model.

\paragraph{Proportional royalty.}
A royalty \(\rho\in[0,1)\) reduces retained resource price to \(p(1-\rho)\):
\begin{equation}
    \theta_i^\rho
    =
    \frac{w_i}{p(1-\rho)q_iK}
    =
    \frac{\theta_i}{1-\rho},
    \qquad
    \bar u_i^\rho=\bar u_i.
    \label{eq:royalty_threshold_sm}
\end{equation}
The royalty shifts participation right without changing physical impact
potential. The decision threshold is not the outside return used for income
accounting. In the original common numeraire, and without recycling receipts,
\begin{equation}
    v_i^\rho=(1-\rho)yu_i+(\bar u_i-u_i)\theta_i,
    \qquad
    G^\rho=\rho y\sum_i u_i.
    \label{eq:royalty_income_sm}
\end{equation}
Here \(G^\rho\) accrues to the state and is not included in actor income.
Outside earnings are unchanged by the royalty.

\paragraph{Gear or efficiency change.}
If \(q_i^s=g_iq_i\), holding \(\bar e_i\) fixed,
\begin{equation}
    \theta_i^s=\frac{\theta_i}{g_i},
    \qquad
    \bar u_i^s=g_i\bar u_i.
    \label{eq:gear_joint_transformation_sm}
\end{equation}
A literal gear subsidy with \(g_i>1\) therefore lowers exit thresholds and
raises impact potentials simultaneously. The orange Figure 4 scenario applies
both transformations with \(g_i=1.5\). Outside income at zero harvesting remains
unchanged because \((g_i\bar u_i)(\theta_i/g_i)=\bar u_i\theta_i\).
This comparison represents the effect of improved catchability, not a fiscal
cost-benefit analysis: the financing cost of gear support is not included.

\paragraph{Effort or seasonal restriction.}
If available effort becomes \(\bar e_i^*=h_i\bar e_i\), then
\begin{equation}
    \bar u_i^*=h_i\bar u_i,
    \qquad 0\leq h_i\leq1,
\end{equation}
while \(\theta_i\) remains unchanged unless the restriction also changes
outside opportunities or costs.

\begin{figure}[htbp]
    \centering
    \includegraphics[width=\textwidth,height=0.68\textheight,keepaspectratio]{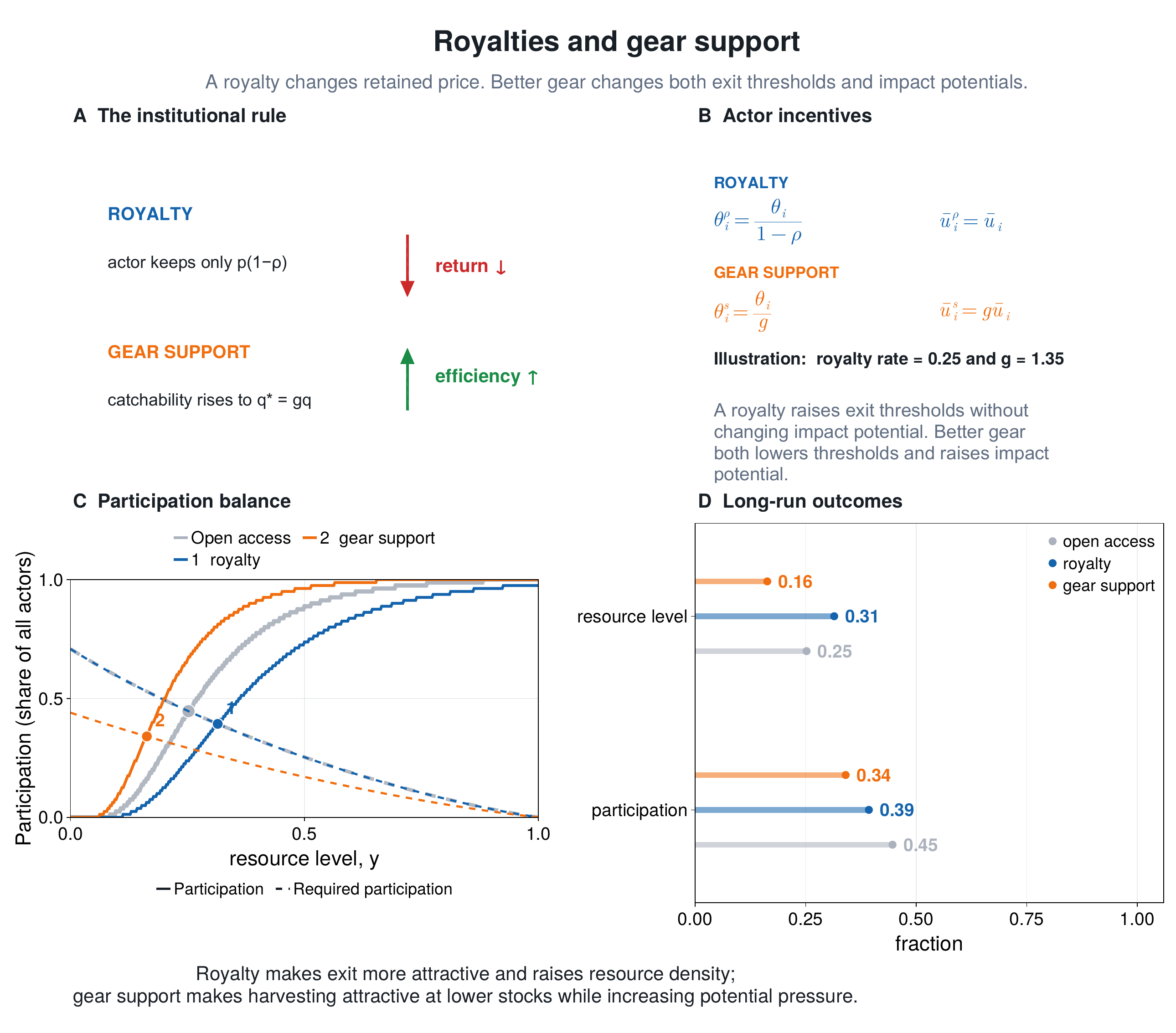}
    \caption{\textbf{Economic instruments must be mapped through their
    dimensional mechanism.}
    Panels show (A) a proportional royalty that reduces
    retained price and gear support that raises catchability, (B) their exact
    transformations of exit thresholds and impact potentials, (C) the simulated
    participation and sustainable-participation geometry, and (D) the resulting
    long-run outcomes. The royalty raises exit thresholds without changing
    impact potentials. Literal gear support simultaneously lowers exit
    thresholds and raises impact potentials, making harvesting attractive at
    lower resource density and increasing potential pressure.}
    \label{fig:economic_policy_explainer_sm}
\end{figure}
\clearpage
\section{Incentive-switch criterion}
\label{sec:incentive_switch}

Actors with better outside opportunities need not exit first. If those same
actors also have sufficiently greater harvesting efficiency, harvesting can
remain profitable for them at lower resource density. The criterion below
identifies when this reversal occurs. The same efficiency advantage raises
impact potential for a given effort endowment.

Let outside opportunity be \(w\) and harvesting efficiency be \(q(w)\), holding
\(p\) and \(K\) fixed:
\begin{equation}
    \theta(w)
    =
    \frac{w}{pKq(w)}.
    \label{eq:theta_of_w}
\end{equation}
Differentiation gives
\begin{equation}
    \frac{\dd\theta}{\dd w}
    =
    \frac{q(w)-wq'(w)}{pKq(w)^2}.
    \label{eq:dthetadw}
\end{equation}
Threshold ordering follows outside-opportunity ordering when
\begin{equation}
    \frac{wq'(w)}{q(w)}<1,
    \label{eq:no_switch_condition}
\end{equation}
and reverses when
\begin{equation}
    \frac{wq'(w)}{q(w)}>1.
    \label{eq:switch_condition}
\end{equation}
The left side is an elasticity: the percentage change in efficiency per
percentage change in outside opportunity. Above one, efficiency rises more
than proportionally with \(w\), and actors with larger \(w\) have lower
thresholds over that range. The condition is local; it gives a global reverse
ordering only if it holds throughout the range being compared.

Impact potential is
\begin{equation}
    \bar u(w)
    =
    \frac{\bar e(w)q(w)}{r}.
    \label{eq:ubar_of_w}
\end{equation}
If \(\bar e(w)\) is constant or increasing, the same efficiency gradient that
lowers thresholds among high-opportunity actors also raises their impact
potentials. Actors with better outside opportunities can then remain active
at lower resource density while exerting greater pressure.

For the power relation
\begin{equation}
    q(w)=Aw^\eta,
    \qquad A>0,
\end{equation}
\cref{eq:theta_of_w} becomes
\begin{equation}
    \theta(w)=\frac{1}{pKA}w^{1-\eta}.
\end{equation}
Thresholds increase with \(w\) if \(\eta<1\), are independent of \(w\) if
\(\eta=1\), and decrease with \(w\) if \(\eta>1\).

\begin{figure}[p]
    \centering
    \includegraphics[width=\textwidth,height=0.68\textheight,keepaspectratio]{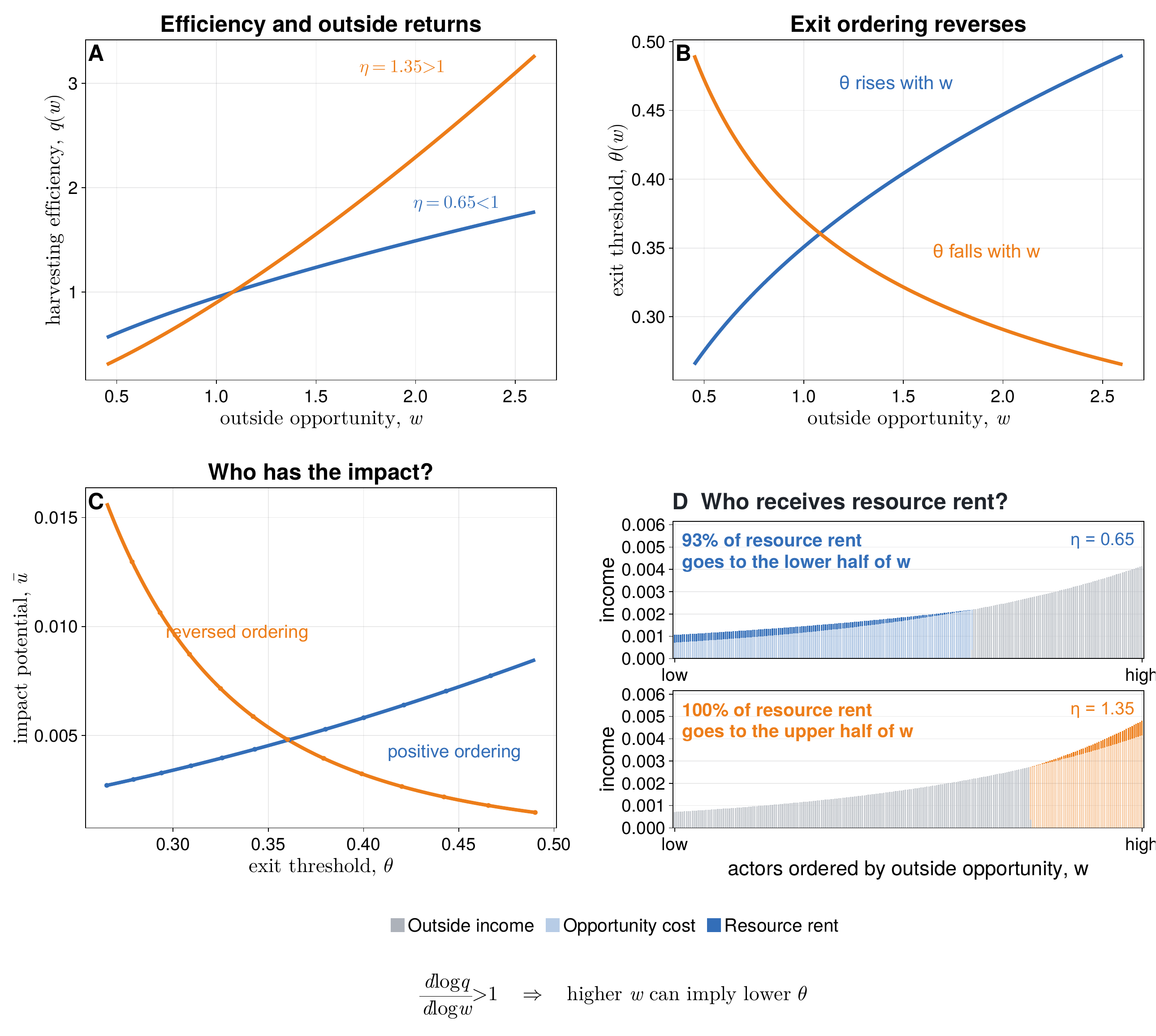}
    \caption{\textbf{Efficiency growth can reverse exit-threshold ordering.}
    (A) Two relationships \(q(w)=Aw^\eta\), normalized to the same efficiency
    at median \(w\). (B) When \(\eta<1\) (blue), outside opportunity grows
    faster than efficiency and \(\theta(w)\) increases. When \(\eta>1\)
    (orange), efficiency grows faster and \(\theta(w)\) decreases.
    (C) Because \(\bar u(w)\) increases with \(q(w)\), the switch also reverses
    the ordering between exit thresholds and impact potentials. (D) Simulated
    income distributions at the resulting attractors, with the same actors kept
    in ascending outside-opportunity order and both panels using the same
    income scale. Gray bars show alternative income,
    lighter segments show opportunity costs, and darker segments show resource
    rent. Under ordinary ordering, actors with low outside opportunities
    receive most resource rent; after efficiency increases more than
    proportionally with \(w\), resource rent
    shifts to actors with high outside opportunities. Curves and actor
    characteristics are deterministic evaluations; income components are
    calculated from the simulated equilibria.}
    \label{fig:incentive_switch_sm}
\end{figure}

The criterion also helps interpret development transitions. Investment in
engines, gear, storage, or infrastructure may initially raise harvesting
efficiency faster than secure outside opportunities. Later changes in wages,
mobility, education, or social protection may instead favor exit. The outcome
depends on how \(w\), \(q\), and \(\bar e\) change within actors, not on their
population means alone.
\clearpage
\section{Computational reproducibility}
\label{sec:reproducibility}

The following software versions, populations, policy settings, and stopping
rules specify the numerical examples. Machine-readable outputs record the
simulated states and convergence checks underlying the figure labels.

\subsection{Software and source snapshot}

The calculations use SED version 0.1.0 with Julia 1.12.5. The checked-in
\texttt{Project.toml} and \texttt{Manifest.toml} fix the dependency graph;
the principal numerical and graphics packages are OrdinaryDiffEq 6.103.0 and
CairoMakie 0.15.6. The source repository is
\url{https://github.com/zahachtah/SED} and is distributed under the MIT
License.

Policy implementations follow Section~\ref{sec:policy_definitions}: binary
strong-sanction exclusion, dynamic clearing of tradable effort rights, the
protected-area equilibrium reduction, and the dimensional royalty and gear
transformations. The generic \texttt{EconomicIncentives} type provides additive
or multiplicative transformations; it does not by itself specify a dimensional
policy mechanism.

The numerical source is frozen in the accompanying archive
\path{anc/reproducibility/SED_numerical_source_2026-11-19.tar.gz}, including
working-tree changes beyond base Git commit \texttt{a12ddaa}. Its content
identifier begins \texttt{dc1d9ead2be73e74}; the full identifier, base commit,
and individual file SHA-256 hashes are recorded in
\path{anc/reproducibility/source_manifest.json}. The adjacent
\texttt{.tar.gz.sha256} file records the archive checksum. This snapshot,
rather than the earlier commit alone, identifies the numerical source used
here.

\subsection{Numerical integration and stopping rules}
\label{sec:numerical_integration}

The primary solver is the adaptive strong-stability-preserving Runge--Kutta
method \texttt{SSPRK432}, with absolute tolerance \(10^{-8}\) and relative
tolerance \(10^{-6}\). There is no fixed time step. A steady-state callback
terminates integration when the absolute and relative changes in the full
state fall below \(10^{-6}\) and \(10^{-4}\), respectively. If the primary
solve fails, the implementation retries with \texttt{Rosenbrock23} and then
\texttt{Tsit5}, using the same tolerances. Figure-specific horizons below are
upper bounds; the callback may terminate a run earlier.

At every explicit solver stage, actor use is projected to
\(0\leq u_i\leq\bar u_i\), resource density to \(0\leq y\leq1\), and
nonnegative auxiliary states (including the tradable-rights price) to their
admissible domains. For tradable rights, price responds to excess use as
defined in Section~\ref{sec:tradable_use_rights}; actor use is not capped at the
aggregate quota during adjustment. Temporary excess use is therefore the
price signal, while a converged binding equilibrium satisfies quota balance
and complementarity. The numerical diagnostics report signed excess use,
quota violation, complementarity error, final price change, solver return
code, and final time.

\subsection{Populations and figure settings}
\label{sec:figure_settings}

Ordered populations use deterministic quantiles and preserve the stated
threshold--impact ordering. Random populations use a fixed pseudorandom seed.
Within every policy comparison, the realized population is sampled once and
held fixed.

\begin{description}
    \item[Figure 2 (dimensional construction).]
    \(N=115\), random sampling, seed 42, and
    \(p=K=r=1\), \(\alpha_i=0.05\). Outside income is lognormal with median
    0.34 and log-scale standard deviation 0.52. Catchability is
    \(q_i=\eta_i(w_i/0.34)^{0.65}\), where \(\eta_i\) is lognormal with median
    0.98 and log-scale standard deviation 0.06. Effort endowments are
    lognormal with median 0.0106 and log-scale standard deviation 0.18.
    Exit thresholds and impact potentials are derived from these dimensional
    variables through
    \(\theta_i=w_i/(p q_i K)\) and
    \(\bar u_i=q_i\bar e_i/r\). The maximum integration horizon is 1600.

    \item[Figure 3 (distributional mechanisms).]
    \(N=100\), ordered quantiles, \(\alpha_i=0.05\), and maximum horizon 1000.
    Unless varied in a panel, thresholds are lognormal with median 0.30 and
    log-scale standard deviation 0.80, and total impact potential is 1.45.
    Panel a uses threshold medians 0.50 with log-scale standard deviations
    0.80, 0.30, and 0. Panel b starts from median 0.50 and log-scale standard
    deviation 0.52, then applies either an additive shift of 0.30 or a
    multiplicative factor of 1.4. Panel c compares total impact potentials
    1.02, 1.45, and 2.28. Panel d uses the same impact ranks, proportional to
    \(0.30+r_i^{2.15}\), in forward and reverse threshold order, each
    normalized to total 1.45. Panel e compares response rates 0.05 and 0.01.

    \item[Figure 4 (policy instruments).]
    \(N=140\), ordered quantiles, \(\alpha_i=0.05\), and maximum horizon 1000.
    Thresholds are lognormal deterministic quantiles spanning approximately
    0.055--0.94. Reverse-ordered lognormal impact ranks span approximately
    0.18--2.20 before normalization to total impact potential 1.24. Exclusive
    rights exclude either the 109 or the 50 actors selected by the stated
    threshold rule. Tradable effort rights use aggregate quota \(Q=0.5\),
    market adjustment rate \(\kappa=0.05\), and either equal rights for all
    actors or equal rights among historical open-access users. Protected-area
    scenarios use protected fraction \(f_p=0.50\), mobility \(m=0.30\), and,
    where shown, tourism multiplier 1.2. The economic-policy examples apply
    either a royalty with retained-price factor \(1/3.47216785\)
    (\(\rho\simeq0.712\)) or a catchability multiplier \(g=1.50\). The latter
    multiplies impact potential by 1.50 and divides thresholds by 1.50.
    Outside earnings and the original income numeraire are preserved; royalty
    receipts accrue to the state without recycling. Each policy simulation
    starts from the open-access attractor. At the gear intervention, normalized
    use is multiplied by \(g\) to preserve initial physical effort. The
    nondimensional response rates remain fixed at 0.05.

    \item[Finite-population supplementary figures.]
    The pedagogical finite population has \(N=10\), with
    \[
    \begin{aligned}
    \boldsymbol{\theta}
      &=(0.08,0.14,0.20,0.27,0.34,\\
      &\hspace{1.8em}0.42,0.51,0.62,0.76,0.90),\\
    \boldsymbol{\bar u}
      &=(0.08,0.11,0.07,0.14,0.10,\\
      &\hspace{1.8em}0.16,0.09,0.13,0.12,0.10).
    \end{aligned}
    \]
    \Cref{fig:attractor_construction_sm} uses \(\alpha_i=0.12\);
    \cref{fig:adjustment_dynamics_sm} compares response rates 0.01, 0.10, and 0.70.

    \item[Supplementary policy explainers.]
    \Cref{fig:exclusive_policy_explainer_sm,fig:tradable_policy_explainer_sm,fig:protected_policy_explainer_sm,fig:economic_policy_explainer_sm}
    use \(N=80\) ordered actors, lognormal threshold quantiles
    spanning 0.08--0.92, reverse-ordered lognormal impact quantiles spanning
    0.18--1.80 and normalized to total 1.18, and \(\alpha_i=0.08\). Their
    policy-specific values are printed in the figure annotations and generated
    directly by \path{scripts/generate_policy_explainers.jl}.

    \item[Empirical-mapping illustration.]
    The dependency-map example uses \(N=240\), random sampling, and seed 37.
    Its conditional distributions and dependencies are specified explicitly
    in \texttt{scripts/generate\_empirical\_mapping.jl}. The population is
    illustrative rather than fitted to an empirical data set.

    \item[Identity illustration.]
    \Cref{fig:identity_extension_sm} uses two actors with
    \(\boldsymbol\theta=(0.20,0.65)\),
    \(\boldsymbol{\bar u}=(0.40,0.50)\), and \(\alpha_i=0.10\).
    Only the second actor incurs identity loss:
    \(\kappa_2=0.125\), \(f_2^0=0.70\), hence \(\beta_2=0.50\);
    the first actor has \(\kappa_1=0\).
    The zero-loss baseline has use \((0.40,0)\) and \(y^*=0.60\).
    The extension has use \((0.40,0.15)\) and \(y^*=0.45\).
    Both solve the same ecological balance; the latter also satisfies the
    modified marginal condition. Curves are calculated analytically and
    endpoints are checked with the package's existing simulation interface,
    using an explicit custom cost and an unchanged monetary-income hook.
    The extension starts from the simulated baseline attractor, with maximum
    horizon 4000. The script is
    \path{scripts/generate_identity_figure.jl}; the separate mechanism is in
    \path{scripts/identity_extension.jl}. No baseline model function is changed.
\end{description}

\subsection{Commands and machine-readable checks}

From the repository root, the complete verification workflow is:

\begin{small}
\begin{verbatim}
julia --project=. -e 'using Pkg; Pkg.instantiate(); Pkg.test()'
bash manuscript/generate_figures.sh
julia --project=. SupplementaryMaterial/scripts/generate_figures.jl
julia --project=. SupplementaryMaterial/scripts/generate_reproducibility_outputs.jl
cd SupplementaryMaterial
latexmk -pdf -interaction=nonstopmode -halt-on-error SED_Supplementary_Material.tex
\end{verbatim}
\end{small}

The last Julia command writes
\texttt{results/main\_figure\_verification.csv}. Each row records the figure,
panel, scenario, population size, sampling mode, seed, resource density,
participation, total pressure, resource-balance residual, resource rent,
retained and gross harvest revenue, opportunity cost, actual and outside-only
earnings, rights transfers, accounting residuals, income totals, Gini
coefficient, solver and return code, final time, and, where applicable, quota,
price, excess-use, and complementarity diagnostics. The file is the numerical
record against which rendered labels can be checked. The following compact
table is generated from the same data rather than transcribed by hand.
The legacy CSV column \texttt{resource\_income} remains an alias for retained
revenue for compatibility; it must not be interpreted as resource rent.

\paragraph{Income-change outputs.}
The alternative rendering of Figure~4 shows
\(\Delta v_i=v_i^{\mathrm{policy}}-v_i^{\mathrm{OA}}\). Both incomes are
evaluated for the same actor, including retained harvest revenue, outside
earnings, and rights transfers, before sorting by baseline exit threshold.
The file \path{anc/results/figure4_income_changes.csv} records the
actor identities, open-access threshold ranks, baseline and policy incomes,
component-level changes, and gain/loss classifications used in the alternative
income-change rendering of Figure 4, generated by
\path{manuscript/incomedifferenceonlyFig4.jl}.
All income-change panels share one symmetric vertical scale and the same
actor order. Gains, losses, and unchanged incomes are classified with
tolerance \(10^{-7}+10^{-6}\max(|v_i^{\mathrm{policy}}|,|v_i^{\mathrm{OA}}|)\).

\begin{table}[htbp]
\centering
\caption{Numerical verification of Figure 4. Resource rent is retained harvest revenue minus forgone outside earnings, before rights transfers. Actor income excludes unrecycled royalty receipts, reported under State. Revenue, opportunity costs, outside earnings, transfers, and accounting and convergence residuals are recorded separately in the accompanying CSV.}
\label{tab:figure4_verification_sm}
\small
\begin{tabular}{@{}llrrrrr@{}}
\toprule
Scenario & $y^*$ & $P^*$ & Rent & Actor income & State & Gini \\
\midrule
open access & 0.205 & 0.436 & 0.062 & 0.309 & 0.000 & 0.139 \\
High threshold exclusion & 0.502 & 0.221 & 0.200 & 0.448 & 0.000 & 0.364 \\
Low threshold exclusion & 0.498 & 0.548 & 0.111 & 0.358 & 0.000 & 0.208 \\
Equal effort rights & 0.500 & 0.223 & 0.200 & 0.447 & 0.000 & 0.044 \\
Historical effort rights & 0.500 & 0.223 & 0.200 & 0.447 & 0.000 & 0.255 \\
Protected area only & 0.439 & 0.479 & 0.074 & 0.321 & 0.000 & 0.154 \\
Protected area + tourism & 0.476 & 0.414 & 0.068 & 0.365 & 0.000 & 0.132 \\
Tax / royalty & 0.500 & 0.223 & 0.022 & 0.269 & 0.178 & 0.073 \\
Gear subsidy & 0.107 & 0.284 & 0.031 & 0.278 & 0.000 & 0.090 \\
\bottomrule
\end{tabular}
\end{table}

\end{document}